\documentclass[10pt,twocolumn,aps,prx,superscriptaddress,longbibliography,eprint]{revtex4-2}

\usepackage{graphicx}
\usepackage{amsmath}
\usepackage{amssymb}
\usepackage{float}
\usepackage{braket}   
\usepackage[shortlabels]{enumitem}
\usepackage[dvipsnames]{xcolor}
\usepackage[colorlinks=true, urlcolor=blue, linkcolor=blue,citecolor=blue, hypertexnames=false]{hyperref}
\usepackage[detect-weight=true,separate-uncertainty=true]{siunitx}
\usepackage{comment}
\usepackage[normalem]{ulem}

\usepackage{cleveref}
\crefname{equation}{Eq.}{Eqs.}
\Crefname{equation}{Equation}{Equations}
\crefname{figure}{Fig.}{Figs.}
\Crefname{figure}{Figure}{Figures}
\crefname{section}{Sec.}{Sects.}
\Crefname{section}{Section}{Sections}
\crefname{table}{Table}{Tables}
\crefname{appendix}{Appendix}{Apps.}
\Crefname{appendix}{Appendix}{Apps.}

\newcommand{\hb}{\hat{b}}
\newcommand{\hbd}{\hat{b}^\dagger}
\newcommand{\hn}{\hat{n}}

\newcommand{\hH}{\hat{H}}

\begin{document}

\title{Shift-Invert Matrix-Product-State Branch Analysis for Superconducting Quantum Processors}

\author{Baptiste Hoyau}
\author{Alexander McDonald}
\author{Benjamin Levitan}
\author{Alexandre Blais}
\affiliation{Institut Quantique and D\'epartement de Physique, Universit\'e de Sherbrooke, Sherbrooke J1K 2R1 QC, Canada}

\date{\today}

\begin{abstract}
As superconducting quantum processors grow in size, modelling large (sub)systems becomes essential to device design and calibration, since residual couplings between nearby modes produce effects that models of small subsystems cannot capture. Such modelling is intrinsically challenging. The Hilbert space grows exponentially with the number of modes, which restricts exact diagonalization to small subsystems. Further, the relevant states (such as computational basis states) are excited dressed states that must often be identified with the bare states from which they originate, in a spectrum that becomes denser with system size. Here, we introduce the shift-invert matrix-product-state branch analysis (SIMBA), which tracks the dressed eigenstate from a chosen bare product state as interactions are gradually turned on. At every step, the state and energy obtained at the previous step serve as the initial state and target energy of a shift-invert calculation on matrix product states. Expressing the Floquet problem in Shirley space extends the method to driven systems. We illustrate SIMBA on two-dimensional arrays of transmon qubits connected by tunable transmon couplers. We compute all single-excitation dressed states of an array of 77 qubits and 136 couplers, with a Hilbert space of dimension $\sim10^{111}$, and identify which of them delocalize. In a $5\times5$ array, we resolve the shifts of the residual ZZ interaction induced by two excited couplers with an estimated error of at most 10~Hz. In the same array under readout drive, with a Hilbert space of dimension $\sim10^{36}$, we locate a measurement-induced transition in which the excitation of the measured qubit is transferred to two couplers. These examples illustrate the kind of information that SIMBA gives access to for devices beyond the reach of exact diagonalization.
\end{abstract}

\maketitle

\section{Introduction}
\label{sec:intro}

Superconducting quantum processors based on circuit quantum electrodynamics~\cite{Blais2021} and transmon qubits~\cite{transmon} have evolved from early proof-of-principle demonstrations~\cite{Majer2007, DiCarlo2009, Kelly2015} to devices with tens to more than a hundred qubits~\cite{google2025below, Hofele2026teleportation, He2025Zuchongzhi,
Jin2025prethermal}. Device modelling has played an essential role throughout this development, both at the design and calibration stages and in the interpretation of experimental results. This role becomes more important with larger systems, as new challenges emerge that are absent in single- or few-qubit devices. Even long before the onset of many-body chaos~\cite{Berke2022spectators,Borner2024}, one must contend with frequency collisions between neighbouring qubits~\cite{Hertzberg2021collisions} and spectator effects, in which the operation of a subset of qubits depends on the state of surrounding modes~\cite{Krinner2020spectators, Cai2021spectators, Zajac2021spectators, Valles2026couplers, Bengtsson2024}. Addressing these challenges thus requires models of the largest possible subsystems---ideally the full device---rather than of small ones~\cite{Hertzberg2021collisions, Klimov2024snake}.

There are, of course, numerous challenges in modelling large quantum devices. Much of the current modelling relies on exact diagonalization of small subsystems, an approach that becomes impractical for the full device beyond a few tens of qubits. Moreover, the relevant states include not only the ground state but also excited dressed states, which determine important quantities such as dispersive shifts, ZZ interactions, hybridization with surrounding modes, and thresholds of drive-induced transitions. These states lie in a spectrum that becomes denser with system size, making it harder to identify which dressed state emerges from which bare state, even in regimes where such an identification remains well-defined. Some of these quantities are also small. For example, residual ZZ interactions must be resolved with sub-kHz precision on energies of about 10~GHz. These difficulties are further compounded in driven systems, where the drive must be treated non-perturbatively and the resulting time-periodic problem has an even denser quasienergy spectrum.

Although the Hilbert space is exponentially large, the states of interest occupy only a small part of it. In processors designed to operate away from the chaotic regime~\cite{Berke2022spectators,Borner2024}, the computational states remain close to product states, even when dressed by interactions, and are therefore weakly entangled. Efficient methods exploit this structure. Perturbative and effective-Hamiltonian approaches treat the couplings as small, but they break down near resonances, where hybridization is strongest. Matrix product states (MPS) instead represent weakly entangled states compactly, at a cost set by their entanglement rather than by the Hilbert space dimension~\cite{Schollwock2011MPS}. Building on this representation, the DMRG-X algorithm targets the eigenstate with the largest overlap with a reference product state~\cite{Khemani2016DMRGX}. It has been applied to transmon arrays of up to $5\times5$ qubits with interleaved couplers~\cite{Gonz2026DMRGX}, to a $2\times4$ array supplemented by shift-invert iterations~\cite{Lange2026DMRGX}, and to fluxonium arrays with transmon couplers~\cite{Zwanenburg2026DMRGX}, while other tensor-network methods have been used to obtain the low-energy states of fluxonium qubits shunted by long Josephson-junction arrays~\cite{DiPaolo2021, Rui2026DMRGX}. However, because it selects eigenstates by overlap rather than by energy, DMRG-X can converge to the wrong eigenstate when the target is strongly hybridized, which requires additional strategies such as multi-target extensions~\cite{Gonz2026DMRGX} or adiabatic ramps of the couplings~\cite{Zwanenburg2026DMRGX}. Shift-invert methods based on MPS~\cite{Yu2017SIMPS,Zhang2023DMRGS,Lange2026DMRGX} instead target eigenstates by energy, but require an accurate estimate of the dressed energy, which is not known in advance in a dense spectrum. For driven systems, branch analysis~\cite{Shillito2022Ionization} and its Floquet extension~\cite{Cohen2023, Dumas2024Ionization} have been generalized to multi-mode systems~\cite{Singh2025MIST, Chapple2026, Hoyau2026MIST, zwanenburg2026Fluxonium}, but rely on diagonalization in the full Hilbert space, which restricts them to a few modes. 

\begin{figure}
    \centering
    \includegraphics[width=\linewidth]{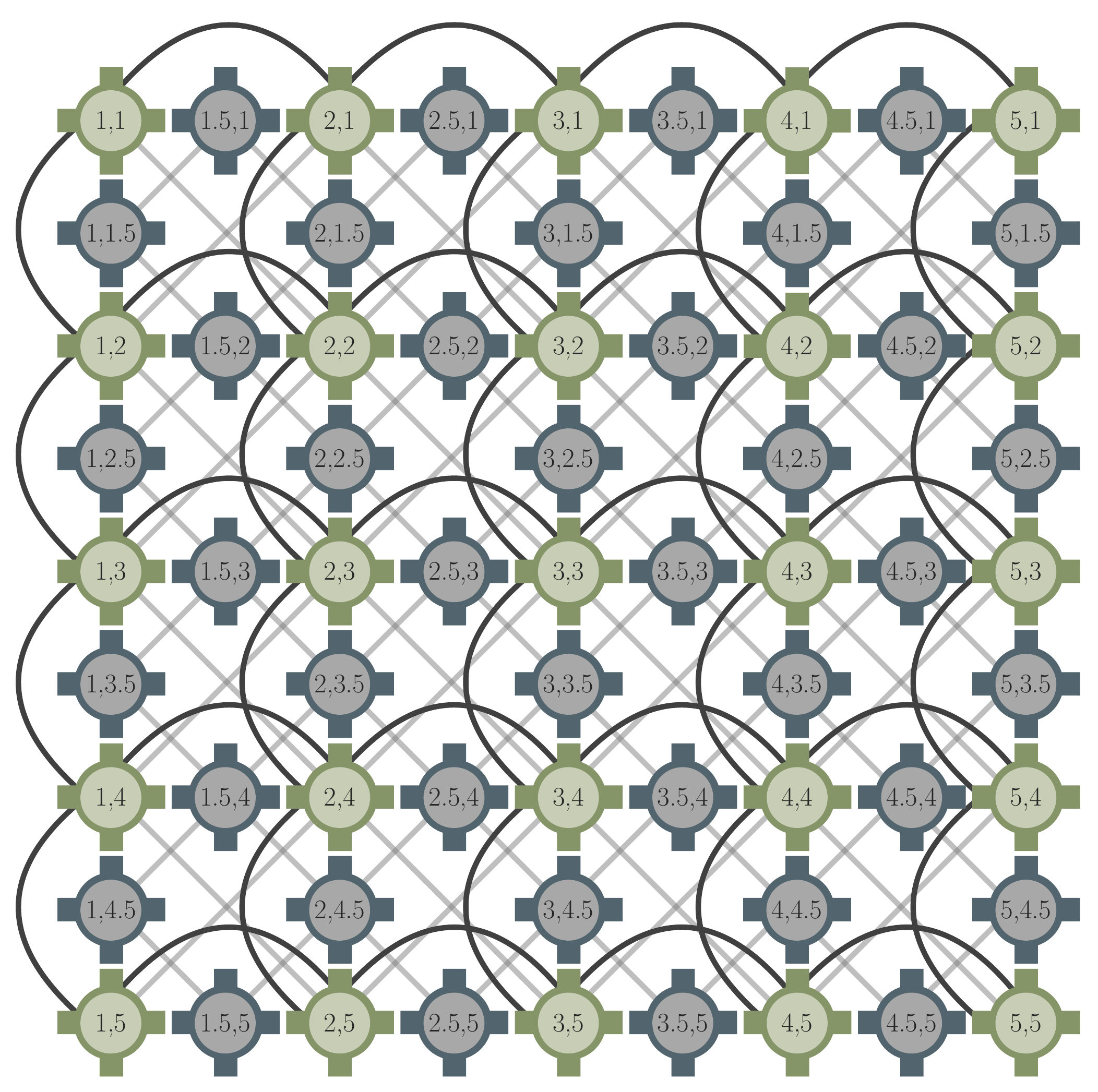}
    \caption{Sketch of the two-dimensional architecture considered in this work, shown for a $5\times5$ array. Transmon qubits (green) are placed on a square lattice, and a tunable transmon coupler (grey) sits between each pair of neighbouring qubits and is capacitively coupled to both with strength $g_{qc}$. Neighbouring qubits are also coupled directly, with strength $g_{q_1q_2}$ (black lines). Light grey lines represent stray couplings between next-nearest-neighbour qubits and between couplers adjacent to the same qubit. Qubits have integer coordinates, and each coupler has one half-integer coordinate; for example, $c_{(3,3.5)}$ couples $q_{(3,3)}$ and $q_{(3,4)}$. The $11\times7$ array simulated in \cref{sec:static} has the same connectivity.}
    \label{fig:5x5_sketch}
\end{figure}

Here, we introduce the shift-invert MPS branch analysis (SIMBA), a method that computes the dressed eigenstate connected to a chosen bare state of a large circuit, together with its energy. Rather than targeting this state directly, we gradually turn on the interactions and follow the eigenstate continuously from the bare state, in the spirit of branch analysis, which defines the dressed state corresponding to that bare state. At each step, a shift-invert MPS calculation~\cite{Yu2017SIMPS,Baiardi2022SIMPS,Zhang2023DMRGS} obtains the eigenstate of the Hamiltonian with slightly stronger interactions, using the state and energy from the previous step as its initial state and target energy. The dressed energy estimate that shift-invert requires is thus constructed along the way rather than known in advance, and using both the structure and the energy of the state allows it to be followed through regions where states strongly hybridize. By expressing the Floquet problem in Shirley space~\cite{Shirley1965, Sambe1973}, the same procedure applies to driven systems. To illustrate SIMBA's power, we apply it to two-dimensional arrays of transmon qubits connected by tunable transmon couplers~\cite{Yan2018Coupler,Sung2021Gates}, the architecture sketched in \cref{fig:5x5_sketch} and used in current large-scale processors~\cite{google2025below}. As in operating devices, the parameters of these arrays are chosen to stay away from the chaotic regime~\cite{Berke2022spectators}.

This paper is organized as follows. \Cref{sec:method} introduces the SIMBA method. In \cref{sec:static}, we apply it to arrays such as the one of \cref{fig:5x5_sketch}, and show that excitations of nearly degenerate couplers delocalize over several modes, which allows coupler excitations to shift the residual ZZ interaction of qubit pairs to which they are not directly connected. In \cref{sec:driven}, we apply SIMBA to driven systems and study the readout of the central transmon of such an array, where we find a measurement-induced transition that transfers the qubit excitation to two couplers. We conclude in \cref{sec:conclusion}.

\section{SIMBA}
\label{sec:method}

We consider a system of $L$ interacting modes, possibly subject to a periodic drive, described by the Hamiltonian $\hH(t) = \hH_\mathrm{s} + \hH_\mathrm{int} + \hH_d(t)$ with 
\begin{align}
    \hH_\mathrm{s} &= \sum_{i=1}^{L}\hH_i,\label{eq:H_s}\\ 
    \hH_\mathrm{int} &=  \sum_{i<j}\hH_{ij},\label{eq:H_int}\\ 
    \hH_d(t) &= \varepsilon_d\cos{(\omega_d t)}\hat{O}_d,
    \label{eq:general_Hamiltonian}
\end{align}
where $\hH_\mathrm{s}$ is the free Hamiltonian of the system, with $\hH_i$ the local Hamiltonian of mode $i$, whose eigenstates and eigenenergies we assume to be known. Moreover, $\hH_\mathrm{int}$ describes the mode-mode interaction, with $\hH_{ij}$ the interaction between modes $i$ and $j$. The last term of $\hH(t)$ describes a drive of amplitude $\varepsilon_d$ and frequency $\omega_d$ acting on a mode $d$ through the local operator $\hat{O}_d$. No assumption is made on the nature of the modes which can be, for example, qubits, couplers or harmonic oscillators. The goal of SIMBA is to obtain, starting from a target bare eigenstate of $\hH_\mathrm{s}$, the appropriate dressed state and energy of the full Hamiltonian that is connected to the target bare state. In other words, the goal is to construct ``branches'' of the driven, interacting many-body system. In the absence of a drive, $\varepsilon_d = 0$, the branches are eigenstates of the many-body Hamiltonian $\hH_\mathrm{s}+\hH_\mathrm{int}$. In the driven case, they are the Floquet modes of the full Hamiltonian $\hH(t)$. By expressing the Floquet problem in Shirley space~\cite{Shirley1965,Sambe1973}, the problem reduces to constructing the branches of a static Hamiltonian, see \cref{sec:driven}. Without loss of generality, in this section we thus present the SIMBA method for a static Hamiltonian.

This section is organized as follows. In \cref{sec:adiabatic}, we present the general idea of the method while in \cref{sec:steps} we describe its individual steps in detail. \Cref{sec:avoided_crossings} discusses the tracking of a branch near avoided crossings, and \cref{sec:mps} gives the MPS formulation of the algorithm. Readers interested only in the final procedure will find the complete algorithm summarized step by step in \cref{sec:algorithm}. 

\subsection{Adiabatic branch construction}
\label{sec:adiabatic}

Starting from a bare eigenstate of the uncoupled system, SIMBA aims to identify the corresponding dressed eigenstate of the interacting Hamiltonian $\hH_\mathrm{s}+\hH_\mathrm{int}$. Following Ref.~\cite{Hoyau2026MIST}, we introduce a dimensionless parameter $\lambda \in [0,1]$ that scales the interactions, defining the family of Hamiltonians
\begin{equation}
    \hH^{(\lambda)} = \hH_\mathrm{s} + \lambda\hH_\mathrm{int}
    \label{eq:adiabatic_Hamiltonian}
\end{equation}
going from the uncoupled system at $\lambda = 0$ to the fully interacting one at $\lambda = 1$. At $\lambda = 0$, the exact eigenstates are product states of the local Hamiltonians $\hH_i$. To obtain the dressed eigenstates of the full system, we turn on the interactions in small steps $\delta\lambda$, corresponding to an adiabatic increase of the interactions~\cite{Zwanenburg2026DMRGX,Hoyau2026MIST}. Given a reference state---a bare eigenstate, in the first step---we use the approach described in the next subsection to obtain the eigenstate of $\hH^{(\delta\lambda)}$ whose overlap with the reference state is largest. This new state then becomes the reference state for the next step. We repeat the procedure until $\lambda = 1$, so that the algorithm follows the target eigenstate continuously from the uncoupled to the fully interacting system. The states obtained along the way form the branch connecting the bare state to its corresponding dressed state.

A failure to follow the branch is itself informative. If the overlap between consecutive states drops abruptly, or if the algorithm fails to converge, this is a signal that the tracked eigenstate is hybridizing strongly with other states, as happens for example at an avoided crossing. Such events signal a breakdown of the correspondence between the bare state and any single dressed state, and this breakdown is often precisely the physics of interest. We return to this point below, where we show how avoided crossings along a branch can be detected and characterized.

As discussed below, the efficiency of SIMBA relies on two complementary features. First, SIMBA represents the eigenstates along the branch as an MPS, which is efficient as long as their entanglement remains sufficiently low. Second, in contrast to purely overlap-based approaches such as DMRG-X, SIMBA uses not only the reference state but also its energy to compute the target eigenstate. This additional information is particularly valuable in an eigenstate tracking approach. Since the interactions are introduced gradually, the state and the energy obtained at each step are usually accurate estimates for the next, which greatly simplifies the eigenstate tracking.

\subsection{Shift-invert branch analysis}
\label{sec:steps}

We use the shift-invert power method to obtain target eigenenergies and states \cite{Luitz2015SI}. Since this method is not specific to tensor networks, we first present its general formulation before discussing its implementation using the tensor-network framework.

The shift-invert power method takes as input a Hamiltonian $\hH$ of unknown eigenenergies and eigenstates labelled $E_k$ and $\ket{E_k}$, respectively, a target energy $E_\mathrm{t}$, and an initial state $|\psi\rangle$. Expanding this state in the eigenbasis of $\hH$, we obtain
\begin{equation}
    |\psi\rangle=\sum_k c_k|E_k\rangle,
    \qquad \sum_k|c_k|^2=1.
\end{equation}
The central idea of the shift-invert method is to repeatedly apply the operator $(\hH-E_\mathrm{t})^{-1}$ to the initial state. Iterating $N$ times yields
\begin{equation}
    |\tilde{\psi}_N\rangle
    = (\hH-E_\mathrm{t})^{-N}|\psi\rangle
    = \sum_k \frac{c_k}{(E_k-E_\mathrm{t})^N}|E_k\rangle,
\label{eq:shift-invert_general}
\end{equation}
where the tilde indicates that the state is not normalized. As $N$ increases, the contribution from the eigenstate whose energy is closest to $E_\mathrm{t}$ is amplified relative to the other components. Consequently, the normalized state converges to a state $|E_n\rangle$ with eigenvalue close to the target energy provided that:
\begin{enumerate}
\item The obtained eigenvalue $E_n$ is uniquely closest to the target energy,
\begin{equation}
|E_n-E_\mathrm{t}|<|E_k-E_\mathrm{t}|
\qquad \forall k\neq n.
\end{equation}
The target energy must also satisfy $E_\mathrm{t}\neq E_k$ for all $k$ so that $(\hH-E_\mathrm{t})^{-1}$ is well defined.
\item The initial state has a nonzero overlap with the target eigenstate, $c_n\neq 0$.
\end{enumerate}
The speed of convergence of the algorithm therefore depends on both the choice of the target energy $E_\mathrm{t}$ and the initial state $|\psi\rangle$. 

In adiabatic branch construction, both $E_{\mathrm{t}}$ and $\ket{\psi}$ are naturally determined from the preceding steps. Indeed, the adiabatic parameter $\lambda$ in \cref{eq:adiabatic_Hamiltonian} allows us to increase the interactions gradually, so that the Hamiltonian changes only slightly between successive steps. For a given step size $\delta\lambda$, the goal is then to identify the target eigenstate at the $n$th step of the branch construction, $\lambda = n\delta\lambda$, using the information obtained at the preceding steps. We first describe the procedure for the first step, and then explain how it is repeated along the branch.

For the first step, we select as target a desired eigenstate of $\hH_\mathrm{s}$, which we denote $|E^{(0)}\rangle$ with corresponding target energy $E^{(0)}$. For a sufficiently small step $\delta\lambda$, the corresponding eigenstate of $\hH^{(\delta\lambda)}$ is expected to remain close to $|E^{(0)}\rangle$, with an energy close to $E^{(0)}$. We therefore initialize the shift-invert algorithm with
\begin{equation}
|\psi\rangle = |E^{(0)}\rangle,
\qquad
E_\mathrm{t} = E^{(0)}.
\end{equation}
Following the convention introduced above, a single shift-invert iteration yields the unnormalized state $|\tilde{\psi}_1\rangle$, which we normalize to $|\psi_1\rangle$. To determine whether this state has converged to an eigenstate of $\hH^{(\delta\lambda)}$, we evaluate its energy variance
\begin{equation}
\begin{aligned}
\operatorname{Var}(\hH^{(\delta\lambda)},|\psi_1\rangle)
&= \langle\psi_1| \big(\hH^{(\delta\lambda)}\big)^2|\psi_1\rangle\\
&\quad - \langle\psi_1|\hH^{(\delta\lambda)}|\psi_1\rangle^2,
\end{aligned}
\label{eq:var_criteria}
\end{equation}
and check whether it lies below a prescribed threshold $\eta^2$, $\operatorname{Var}(\hH^{(\delta\lambda)},|\psi_1\rangle) 
< \eta^2$. Since an exact eigenstate has zero energy variance, this provides a measure of convergence toward an eigenstate. If the state has not converged, we perform another shift-invert iteration, updating the initial state and target energy according to
\begin{equation}
|\psi\rangle = |\psi_1\rangle,
\qquad
E_\mathrm{t} = \langle \psi_1|\hH^{(\delta\lambda)}|\psi_1\rangle.
\label{eq:update_step}
\end{equation}
The updated state and target energy refine the estimates of the eigenstate and eigenvalue we seek. In practice, we add a small offset to $E_\mathrm{t}$ to ensure it does not coincide with an exact eigenvalue, so that $\hH-E_{\mathrm{t}}$ remains nonsingular. This procedure is repeated until the variance criterion is satisfied. The state $|\psi_N\rangle$ obtained after $N$ iterations is thus an approximate eigenstate of $\hH^{(\delta\lambda)}$. 

As described, this procedure results in an eigenstate of the interacting system, but there is no guarantee that this state is adiabatically connected to the initial target state $\ket{E^{(0)}}$. To check this, we compute its overlap with the reference state and require that
\begin{equation}
|\langle\psi_N|E^{(0)}\rangle|^2 > 1-\delta,
\label{eq:overlap_criteria}
\end{equation}
where $\delta$ is a prescribed tolerance. If both criteria are satisfied, we identify the state and energy at $\delta\lambda$, within the prescribed tolerances, as
\begin{equation}
|E^{(\delta\lambda)}\rangle \simeq |\psi_N\rangle,
\qquad
E^{(\delta\lambda)} \simeq \langle \psi_N|\hH^{(\delta\lambda)}|\psi_N\rangle.
\end{equation}
If the overlap criterion is not satisfied, however, we cannot reliably identify the resulting eigenstate with the target branch. We therefore repeat the procedure with a smaller step $\delta \lambda$. Introducing an integer refinement parameter $K$, we reduce the step size to $\delta\lambda/K$ and apply the procedure successively at each intermediate value, refining again if necessary. By adiabatic continuity, provided the target eigenstate remains sufficiently isolated from the rest of the spectrum, small changes in the Hamiltonian lead to small changes in its eigenstates, which facilitates the construction of the desired branch. The step is refined in the same way if the variance criterion remains unsatisfied after a prescribed number of shift-invert iterations.

The subsequent steps proceed identically, with $|E^{(n\delta\lambda)}\rangle$ serving as the reference state at step $n+1$. Note that the overlap is always evaluated with respect to the state obtained at the preceding step. The dressed state at $\lambda = 1$ may therefore have a small overlap with the bare state from which it originates, while remaining connected to it by a chain of states that each nearly coincide with their predecessor. The sequence $\{|E^{(n\delta\lambda)}\rangle\}$ constitutes the branch of state $\ket{E^{(0)}}$ \cite{Dumas2024Ionization}, and it is adiabatic continuity, rather than any direct resemblance, that defines the correspondence between bare and dressed states. This continuity holds at the resolution set by the step and the tolerances. Avoided crossings too narrow to be resolved are traversed diabatically, as discussed in the next subsection.

The initialization of the shift-invert algorithm can be further improved by exploiting the smooth evolution of the energy along the branch. Rather than using the eigenvalue obtained at the preceding step directly as the initial target energy $E_\mathrm{t}$, we extrapolate the expected energy from the previously computed eigenvalues. In practice, we use a quadratic extrapolation from the last three energies. This improved initialization becomes particularly important as the number of modes increases and the spectrum becomes increasingly dense, as well as near avoided crossings, where accurately targeting the desired eigenstate becomes more challenging.

\subsection{Branch tracking near avoided crossings}
\label{sec:avoided_crossings}

\begin{figure}
    \centering
    \includegraphics[width=\linewidth]{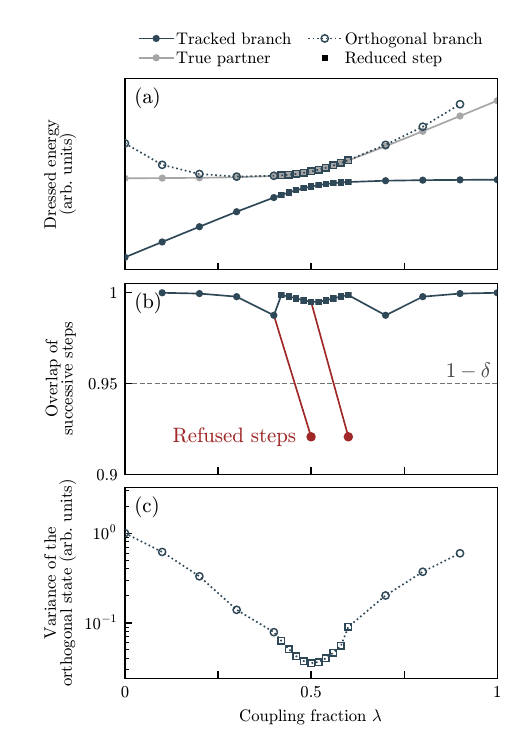}
    \caption{Sketch of branch tracking through an avoided crossing. (a) Energy of the tracked branch (filled blue circles) as a function of $\lambda$. The open blue circles show the energy of the orthogonal state of \cref{eq:orthogonal}, and the grey circles that of the partner eigenstate involved in the avoided crossing. Close to the avoided crossing, the orthogonal state coincides with the partner state, so that the energy difference between the two branches gives the gap $\Delta_{\mathrm{ac}}$. Away from the avoided crossing, the two differ. (b) Overlap between consecutive states along the tracked branch. When a step (red) falls below the threshold $1-\delta$ indicated by the dashed line, it is rejected and subdivided into $K$ substeps, which refines the step around the avoided crossing. Here $1-\delta = 0.95$ and $K = 5$. (c) Energy variance of the orthogonal state, which is minimal at the avoided crossing.
    }
    \label{fig:avoided_crossing_sketch}
\end{figure}

The main challenge of labelling methods based on adiabatic continuation arises near avoided crossings. There, the continuation can either follow the eigenstate adiabatically through the avoided crossing, in which case the branch exchanges its character with that of its partner, or jump across the gap and keep its character. Which of the two states SIMBA chooses depends strongly on the step size $\delta\lambda$. Which state \emph{should} be chosen depends on context, as we discuss below. A step that is too large can skip over an avoided crossing entirely, while a step that is too small resolves ever-narrower avoided crossings and slows down the computation. The overlap criterion offers a way out of this trade-off. Away from avoided crossings, consecutive states along a branch have a large overlap, and the branch can be followed with a large step. Close to an avoided crossing, the tracked state changes rapidly and the overlap drops~\cite{Shillito2022Ionization}. When it falls below the threshold, signalling that the tracked state has potentially changed too much over one step, the refinement procedure is triggered, and the step is subdivided by the factor $K$ only where it is needed. We sketch this in \cref{fig:avoided_crossing_sketch}(a), which shows an avoided crossing of a tracked branch (filled blue symbols). Panel (b) shows the overlap of successive steps. Close to the avoided crossing, the overlap drops below the acceptance threshold (dashed horizontal line) in two consecutive steps (circles) and the step size is reduced to traverse the avoided crossing adiabatically (squares). The overlap criterion therefore acts both as the condition for adiabatic continuation and as a safeguard near avoided crossings, combining a large step along most of the branch with a fine resolution around the gap.

Nevertheless, avoided crossings are not guaranteed to be captured when the dressed states are obtained via the shift-invert power method. Capturing an avoided crossing with gap $\Delta_{\mathrm{ac}}$ requires the standard deviation threshold to satisfy $\eta < \Delta_{\mathrm{ac}}/2$. Indeed, consider the limit where only two eigenstates $|E_1\rangle$ and $|E_2\rangle$ of $\hH$ are involved, with $\Delta_{\mathrm{ac}} = E_1 - E_2$. Any superposition $|\psi\rangle = \sqrt{1-\epsilon^2}|E_1\rangle + \epsilon|E_2\rangle$ then has an energy variance
\begin{equation}
    \operatorname{Var}(\hH,|\psi\rangle) = \epsilon^2(1-\epsilon^2)\Delta_{\mathrm{ac}}^2 \leq \Delta_{\mathrm{ac}}^2/4.
    \label{eq:var_gap}
\end{equation}
When $\eta$ exceeds $\Delta_{\mathrm{ac}}/2$, every such superposition satisfies the variance criterion. The converged state is then not uniquely defined, its energy is uncertain by an amount comparable to the gap, and the two branches cannot be distinguished. Resolving an avoided crossing therefore requires lowering $\eta$ below half its gap. Fixing the threshold $\eta$ therefore amounts to choosing which avoided crossings the branch sees. Those with gaps $\Delta_{\mathrm{ac}} < 2\eta$ are passed diabatically by the tracked state, guided by the overlap criterion and the energy extrapolation, while those with larger gaps are resolved. 

Whether a given avoided crossing should be resolved depends on what the branch label is meant to represent, which in turn depends on the adiabatic tuning parameter. If the parameter is varied in time, as is the drive amplitude $\varepsilon_d$ in Eq.~\eqref{eq:general_Hamiltonian}, a gap that is too small to be followed at the rate of this variation should be crossed diabatically, as quantified by the Landau--Zener formula, and $\eta$ can be chosen accordingly. The coupling parameter $\lambda$ has no such interpretation, since it is only a numerical tool and only the states at $\lambda=1$ are observable. In that case, no time-dependent problem sets the scale of $\eta$, and labelling the dressed states is a matter of convention. The outcome of an interaction branch should therefore be examined a posteriori. If the state reached at $\lambda=1$ does not resemble its bare state, this does not prove that no dressed state close to the bare one exists, since the label may have been exchanged at a resolved avoided crossing along the way. Such an avoided crossing can then be revisited and the branch switched to its partner, which is obtained from the orthogonal branch introduced below. Finally, this discussion assumes isolated avoided crossings between two branches. The regime in which many branches hybridize at once, such as branch bunching~\cite{Dumas2024Ionization}, is outside the scope of the present work.

Because each branch is computed independently, we have a priori no knowledge of the partner branch involved in a resolved avoided crossing, nor of the size of the gap. Here we show that both pieces of information are in fact already contained in the tracked branch. Let us suppose that we have obtained the dressed state $|E^{(\lambda)}\rangle$ at a step $\lambda$, as well as the state $|E^{(\lambda+\delta\lambda)}\rangle$ one step farther along the same branch. The latter can be decomposed into a component along $|E^{(\lambda)}\rangle$ and a component orthogonal to it,
\begin{equation}
    |E^{(\lambda+\delta\lambda)}\rangle = \alpha|E^{(\lambda)}\rangle + \beta|E_\perp^{(\lambda)}\rangle,
    \label{eq:orthogonal}
\end{equation}
where $\alpha = \langle E^{(\lambda)}|E^{(\lambda+\delta\lambda)}\rangle$, $|\beta|^2 = 1 - |\alpha|^2$, and the normalized orthogonal state $|E_\perp^{(\lambda)}\rangle$ satisfies $\langle E^{(\lambda)}|E_\perp^{(\lambda)}\rangle = 0$. The orthogonal states obtained along the branch form a collection, which we refer to as the orthogonal branch. The character of an orthogonal state depends on its proximity to a resolved avoided crossing. To first order in $\delta\lambda$, perturbation theory gives
\begin{equation}
    \beta|E_\perp^{(\lambda)}\rangle \simeq \delta\lambda \sum_{k} \frac{\langle E_k|\hH_\mathrm{int}|E^{(\lambda)}\rangle}{E^{(\lambda)} - E_k}\,|E_k\rangle,
\end{equation}
where the sum runs over the eigenstates $|E_k\rangle$ of $\hH^{(\lambda)}$ other than $|E^{(\lambda)}\rangle$, and $E_k$ and $E^{(\lambda)}$ are the corresponding energies. Far from an avoided crossing, many terms contribute with comparable weights, and the orthogonal state is a superposition of many eigenstates with a large energy standard deviation. However, close to an avoided crossing, the weight of the partner state, which is nearly on resonance, dominates the sum. In other words, the orthogonal state reduces to the partner state there. This is illustrated in \cref{fig:avoided_crossing_sketch}(a), which shows the tracked branch (filled blue symbols) together with the orthogonal branch (open blue symbols) close to an avoided crossing. For the system used in this illustration, the actual partner state can easily be obtained (grey symbols). As expected from the above argument, the orthogonal branch is close to it in the vicinity of the  avoided crossing. Moreover, the standard deviation of $|E_\perp^{(\lambda)}\rangle$ with respect to $\hH^{(\lambda)}$ drops sharply at this point, as illustrated in \cref{fig:avoided_crossing_sketch}(c), which provides a direct way of detecting it along a branch. A single tracked branch thus allows us to detect the avoided crossing, to build the partner branch locally and to obtain the size of the gap.

\subsection{AMEn shift-invert MPS solver}
\label{sec:mps}

We have so far discussed the shift-invert branch analysis independently of any particular representation of the quantum states involved. Implemented naively, the method would be limited to small systems since a generic state of $L$ modes with local dimension $d$ requires $d^L$ complex coefficients. SIMBA circumvents this limitation by representing states as matrix product states (MPS)~\cite{Schollwock2011MPS}
\begin{equation}
    |\psi\rangle
    = \sum_{s_1,\ldots,s_L}
    \sum_{a_1,\ldots,a_{L-1}}
    \psi^{(s_1)}_{a_1}
    \psi^{(s_2)}_{a_1,a_2}
    \cdots
    \psi^{(s_L)}_{a_{L-1}}
    \ket{\boldsymbol{s}},
    \label{eq:MPS_definition}
\end{equation}
with $\boldsymbol{s} = (s_1,\ldots,s_L)$ and where $s_i$ labels the local basis states of mode $i$. The bond indices $a_{i-1}$ and $a_i$ of the local tensor $\psi^{(s_i)}$ run from 1 to $\chi_{i-1}$ and $\chi_i$, respectively. The integers $\{\chi_i\}$ are the bond dimensions, and they control both the accuracy and the cost of the representation. The number of parameters needed to represent the state scales as $Ld\chi^2$ in the MPS form rather than $d^L$, where $\chi = \max_i \chi_i$, and the bond dimension required to describe a state grows with its entanglement. The representation is therefore efficient for weakly entangled states, which include the bare states of $\hH_\mathrm{s}$, for which $\chi = 1$, and the dressed states connected to them as long as they remain weakly hybridized.

Operators are represented in the same way, as matrix product operators (MPO)~\cite{Schollwock2011MPS}
\begin{equation}
    \hat{O}
    =
    \sum_{\boldsymbol{s},\boldsymbol{s}'} O^{(s_1s_1')}_{a_1}O^{(s_2s_2')}_{a_1,a_2}
    \cdots
    O^{(s_Ls_L')}_{a_{L-1}}
    |\boldsymbol{s}\rangle\langle\boldsymbol{s}'|,
    \label{eq:MPO_definition}
\end{equation}
where each local tensor $O^{(s_is_i')}$ is a matrix of dimensions $w_{i-1}\times w_i$, and $w=\max_i w_i$ is the bond dimension of the MPO. In a two-dimensional architecture, the modes must be ordered along a one-dimensional path covering the chip, which inevitably turns some couplings between neighbouring modes on the chip into long-range couplings along this path. As a consequence, a direct construction of the MPO of the Hamiltonian in \cref{eq:adiabatic_Hamiltonian} generally requires a bond dimension that increases linearly with the number of modes~\cite{Hubig2017MPO,Rui2026DMRGX}. This construction is highly redundant, however, and MPO compression techniques~\cite{Parker2020MPO,Hubig2017MPO,Rui2026DMRGX} substantially reduce the bond dimension, which then depends on the width of the array rather than on its total size.

\begin{figure}[t]
    \centering
    \includegraphics[width=0.9\linewidth]{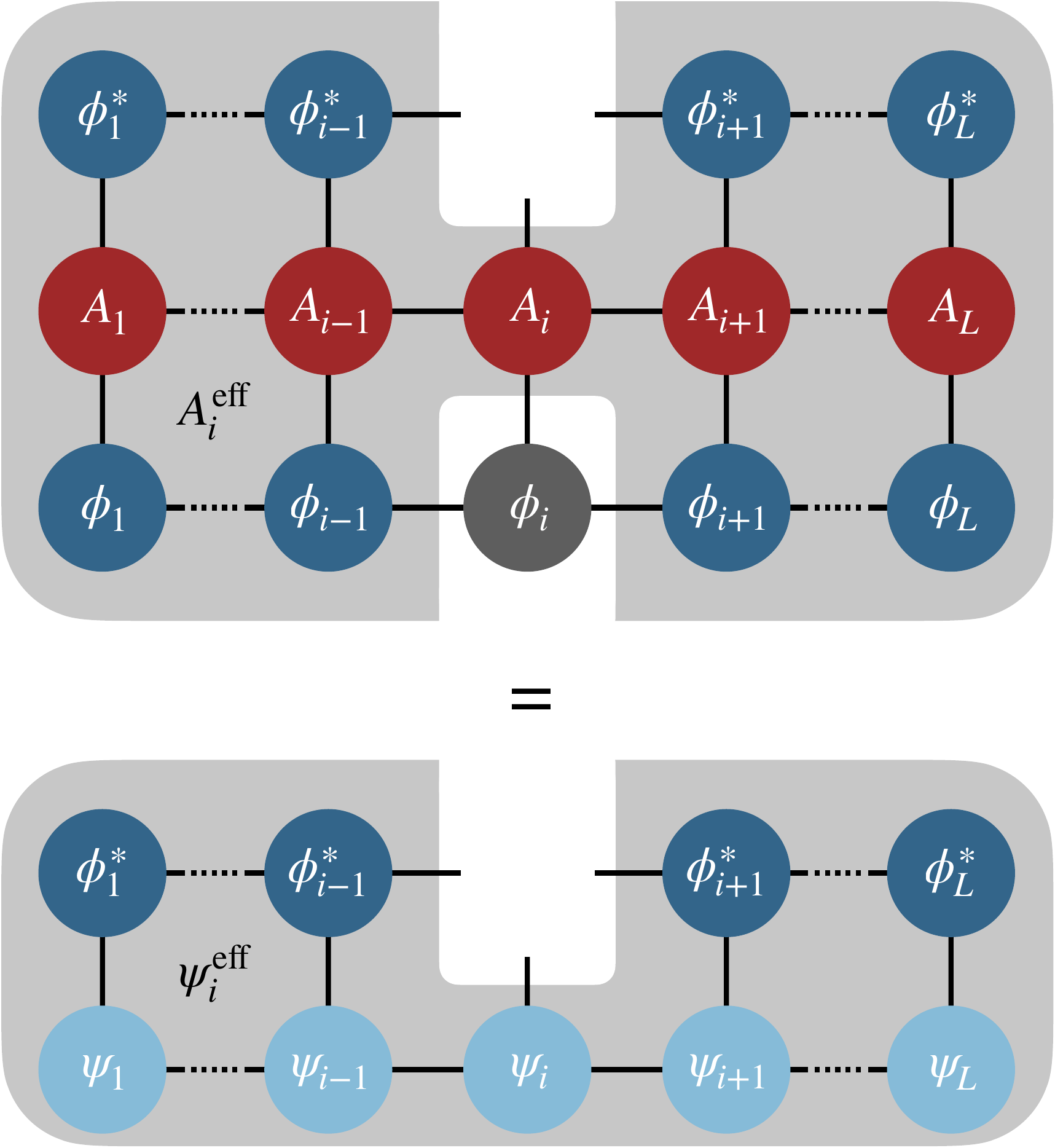}
    \caption{Pictorial representation of \cref{eq:var_prescription}. The MPO $A$ and the MPS $|\psi\rangle$ are represented according to the conventions introduced in \cref{eq:MPO_definition,eq:MPS_definition}, respectively. The effective operator $A_i^{\mathrm{eff}}$ is obtained by contracting the left and right environments surrounding site $i$, while the effective vector $\psi_i^{\mathrm{eff}}$ is constructed analogously. The local tensor $\phi_i$ is then the variational degree of freedom. Since $A$ is Hermitian and positive definite, the effective operator $A_i^{\mathrm{eff}}$ inherits these properties, allowing the resulting local linear system to be solved using standard numerical methods.}
    \label{fig:Effective_system.pdf}
\end{figure}

With these representations, we obtain the energies, variances and overlaps required by the algorithm using standard tensor-network contractions~\cite{Schollwock2011MPS}. The shift-invert step is less straightforward. It relies on repeatedly applying the inverse of the shifted Hamiltonian, but constructing this inverse as an MPO is generally impractical, requiring prohibitively large bond dimensions. Instead, we variationally construct an MPS $|\phi\rangle$ that approximates the state $|\tilde\psi_2\rangle =(\hH-E_{\mathrm{t}})^{-2}|\psi\rangle$, without ever forming the inverse operator~\cite{Zhang2023DMRGS}. We use the squared operator instead of the more natural $(\hH-E_{\mathrm{t}})^{-1}$ because of to the way linear systems are solved variationally. Indeed, consider a given Hermitian positive-definite matrix $A$ and the norm it induces on the Hilbert space $\|b\|_A^2 \equiv \langle  b, A b\rangle = \langle A b, b \rangle$. The distance between an arbitrary vector $x$ and the solution $x_*$ to the linear system $A x_* = b$ can then be written as  
\begin{equation}
    \|x_*-x\|_A^2
    = \langle x,Ax\rangle
    -2\operatorname{Re}\langle x,b\rangle
    + c,
    \label{eq:target_J}
\end{equation}
where $c$ is a constant independent of $x$. Positive-definiteness of $A$ ensures the solution $x_*$ is the unique minimum of this function. A suitable $A$ for our purposes is therefore $A=(\hH-E_\mathrm{t})^2$, which is positive definite provided that $E_\mathrm{t}$ does not coincide exactly with an eigenvalue of $\hH$. With both the right-hand side $b=|\psi\rangle$ and the solution $x=|\phi\rangle$ represented as MPS, we minimize \cref{eq:target_J} with respect to one local tensor at a time, which leads to the variational condition~\cite{Dolgov2014AMEn,Yu2017SIMPS,Zhang2023DMRGS}
\begin{equation}
    \frac{\partial}{\partial \phi^{(s_i)*}_{a_{i-1},a_i}}
    \langle\phi|A|\phi\rangle
    =
    \frac{\partial}{\partial \phi^{(s_i)*}_{a_{i-1},a_i}}
    \langle\phi|\psi\rangle,
    \label{eq:var_prescription}
\end{equation}
where the derivatives are taken with respect to the complex conjugate of the local tensor at site $i$. A diagrammatic representation of this condition is shown in \cref{fig:Effective_system.pdf}. Since both sides are linear in the tensor at site $i$, the condition reduces to a local linear system
\begin{equation}
    A_i^{\mathrm{eff}} \phi_i = \psi_i^{\mathrm{eff}},
\end{equation}
where the effective operator $A_i^{\mathrm{eff}}$ and the effective vector $\psi_i^{\mathrm{eff}}$ are obtained by contracting the tensor network surrounding site $i$.

With this implementation, each variational solution directly approximates $|\tilde{\psi}_2\rangle=(\hH-E_\mathrm{t})^{-2}|\psi\rangle$. It therefore performs two iterations of the power method of \cref{sec:steps} at once, which enhances the convergence toward the target eigenstate. The price to pay is the construction of the squared MPO, whose bond dimension can in principle scale quadratically with that of the original MPO. To reduce the associated computational cost, we compress the squared MPO before performing the variational optimization~\cite{Hubig2017MPO,Parker2020MPO}.

We then optimize the MPS $|\phi\rangle$ through successive sweeps along the tensor network, as in the standard shift-invert MPS algorithm~\cite{Yu2017SIMPS}. Since we perform the optimization one site at a time, however, a naive implementation keeps the bond dimensions fixed throughout the calculation. The bond dimensions would then have to be chosen in advance, which introduces a trade-off between accuracy and computational cost. If they are too small, the MPS cannot represent the solution accurately, and if they are too large, the local linear systems become unnecessarily expensive to solve. The DMRG-S algorithm~\cite{Zhang2023DMRGS} overcomes this limitation with a two-site update, in which two neighbouring tensors are optimized together and then split by a singular value decomposition. The bond dimensions can then adapt, but the local problems are $d$ times larger. Here we employ instead the alternating minimal energy (AMEn) algorithm~\cite{Dolgov2014AMEn}, which adaptively increases the bond dimensions during the optimization while keeping the cost of a one-site update. This `enrichment' can, however, leave the MPS with a larger bond dimension than necessary, which slows down the subsequent steps. To prevent this, once a step has passed both the variance and the overlap checks, we compress the accepted state with a standard SVD truncation~\cite{Schollwock2011MPS}, down to the smallest bond dimension for which the variance criterion is still satisfied. The accuracy of the state is thus preserved, while its bond dimension is kept from growing unnecessarily along the branch.

\subsection{Summary of the algorithm}
\label{sec:algorithm}

The complete SIMBA procedure consists of:

\begin{enumerate}[i]
    \item
    Choose a bare state $|E^{(\lambda=0)}\rangle$, which is a product state and therefore admits an exact MPS representation with bond dimension $\chi=1$. Choose also the initial step size $\delta\lambda$, the thresholds $\eta$ and $\delta$, and the refinement parameter $K>1$.

    \item
    At step $n+1$, initialize the AMEn shift-invert MPS solver iterations with the state obtained at the previous step
    \begin{equation}
        |\psi\rangle=|E^{(n\delta\lambda)}\rangle,
    \end{equation}
    and estimate the target energy $E_\mathrm{t}$ by extrapolating up to three previously computed eigenvalues, $E^{(m\delta\lambda)}$ with $m = n-2, n-1,n$. Repeat the AMEn shift-invert MPS iterations, updating $E_\mathrm{t}$ to the energy of the current state after each iteration following \cref{eq:update_step}, until the state $|\psi_N\rangle$ obtained after $N$ iterations satisfies
    \begin{equation}
        \operatorname{Var}(\hH^{(n\delta\lambda+\delta\lambda)},|\psi_N\rangle) < \eta^2.
    \end{equation}

    \item
    Once the variance criterion is satisfied, check that the overlap with the preceding eigenstate satisfies
    \begin{equation}
        |\langle\psi_N|E^{(n\delta\lambda)}\rangle|^2 > 1-\delta.
    \end{equation}
    If it does, compress $|\psi_N\rangle$ with an SVD truncation, down to the smallest bond dimension for which the variance criterion is still satisfied, and denote the result again by $|\psi_N\rangle$. Then accept this state, defining the branch at this step
    \begin{equation}
        \begin{aligned}
        |E^{(n\delta\lambda+\delta\lambda)}\rangle &\simeq |\psi_N\rangle,\\
        E^{(n\delta\lambda+\delta\lambda)} &\simeq \langle\psi_N|\hH^{(n\delta\lambda+\delta\lambda)}|\psi_N\rangle,
        \end{aligned}
    \end{equation}
    and proceed to the next step in $\lambda$.

    \item
    If either the overlap criterion fails or the variance criterion remains unsatisfied after a prescribed number of iterations, refine the step by subdividing the current interval into $K$ substeps, $\delta\lambda \rightarrow \delta\lambda/K$. Repeat Steps~ii--iii successively at each new intermediate value of $\lambda$.
\end{enumerate}

The procedure is repeated until $\lambda=1$, yielding the dressed eigenstate connected to the initial bare state, together with the full branch between them. Along the branch, the orthogonal state of \cref{eq:orthogonal} can be monitored to detect and characterize avoided crossings. The following sections apply SIMBA to two examples, first a static system and then a driven one.

\section{Static system}
\label{sec:static}

We now illustrate the use of SIMBA to compute properties of a transmon-based processor in the absence of a drive, with two examples chosen to highlight different capabilities of the method. The first is the delocalization of dressed states, which shows that SIMBA gives access to the dressed states of very large systems. The second is the ZZ interaction in the presence of excited spectators, which shows that SIMBA can access excited states and resolve their energies at the Hz level even for large systems. Both quantities are directly related to unwanted interactions between qubits in the idle regime, where preserving the localization of the computational states and suppressing residual couplings are essential to minimize errors. We first describe the simulation setup, and then present the two examples in turn.

\subsection{Transmon-based processor}

We consider a transmon-based processor composed of an array of transmon qubits (green) interacting via tunable couplers (grey), see \cref{fig:5x5_sketch} illustrating a $5\times 5$ transmon array. Following Ref.~\cite{google2025below}, we take the couplers to be transmon-like modes~\cite{Yan2018Coupler,Sung2021Gates}. In this array, each coupler is capacitively connected to a pair of qubits. We also account for direct capacitive interaction between pairs of nearest-neighbour qubits (black lines), as well as interaction between next-nearest-neighbour qubits and couplers (light grey lines). While the former is used to tune off the interaction and are thus part of the design of the architecture~\cite{Yan2018Coupler}, the latter are used to model unwanted, stray interactions. With these choices, the system Hamiltonian takes the form of \cref{eq:H_s} where for mode $i$ we have \cite{transmon}
\begin{equation}\label{eq:H_transmon_i}
\hH_i = 4E_{C_i}\hn_i^2 - E_{J_i}\cos\hat{\varphi}_i,
\end{equation}
with $E_{C_i}$ the charging energy, $E_{J_i}$  the Josephson energy, $\hat{\varphi}_i$ the phase, $\hn_i$ the conjugate charge. 
The interaction Hamiltonian results from the capacitive mode-mode interaction and takes the form \cite{Blais2021}
\begin{equation}
    \hH_\mathrm{int} = \sum_{i<j} J_{ij} \hn_i \hn_j,
    \label{eq:7x7}
\end{equation}
where $J_{ij}$ represents the coupling strength between modes $i$ and $j$.

We take the (bare) qubit frequencies to be in the range $\omega_q/2\pi \in [6,7]$~GHz, see \cref{tab:frequencies} of \cref{app:2nd_order}.  Moreover, to minimize hybridization we impose that nearest-neighbour qubits are detuned by at least $300$~MHz and next-nearest neighbours by at least $100$~MHz. Following Ref.~\cite{Sung2021Gates}, we take the  charging energy to be $E_{C_q}/h = 200$~MHz for the qubits and $E_{C_c}/h = 100$~MHz for the couplers. The qubit-coupler interaction strength is $g_{qc}/2\pi = J_{qc} n_{q,\mathrm{zpf}} n_{c,\mathrm{zpf}}/2\pi = 80$~MHz, where $n_{i,\mathrm{zpf}}$ represents the zero-point fluctuation of the charge operator $\hat{n}_i$ \cite{Blais2021}, and $J_{qc}$ is the coupling appearing in \cref{eq:7x7}. The interaction strength between nearest-neighbour qubits is much weaker at $g_{q_iq_j}/2\pi = 5$~MHz. These values are typical of those used in experiments \cite{Sung2021Gates, Li2020DDR}. Finally, we also account for stray couplings between next-nearest-neighbour qubits and between nearest-neighbour couplers which we take to be $g_{ij}/2\pi = 500$~kHz, one order of magnitude lower than the direct qubit-qubit coupling.

The transmon coupler relies on the interference between the two qubit-qubit interaction paths, indirectly via the coupler and via direct qubit-qubit coupling $J_{qi,qj}$, to turn on and off the coupling by adjusting the coupler frequency \cite{Yan2018Coupler}. Here, we set all the couplers to their off state. More precisely, we choose each coupler frequency to minimize the residual ZZ interaction between the pair of qubits it couples. This quantity is defined as
\begin{equation}
    \zeta = \bar{E}_{110} - \bar{E}_{010} - \bar{E}_{100} + \bar{E}_{000},
    \label{eq:ZZ_isolated}
\end{equation}
where $\bar{E}_{q_1q_2c}$ are dressed energies with $q_1,q_2$ labelling the qubit states, and $c$ the coupler state. In practice, because the detuning between the neighbouring qubits is larger than the magnitude of their anharmonicity, there is no exact cancellation of the ZZ interaction~\cite{Stehlik2021ZZ}. We thus fix each coupler frequency such that the ZZ interaction is minimized without being exactly cancelled. This  minimization is performed independently for each coupler and its pair of neighbouring qubits. This results in the couplers being about 1~GHz above the qubits. Crucially, as implied by \cref{eq:ZZ_isolated}, the minimization of this quantity assumes the couplers to be in their ground state \cite{Yan2018Coupler}. 

\subsection{State delocalization}
\label{sec:delocalization}

With all couplers at their off point, every mode is far detuned from the modes it couples to, and the effective qubit--qubit exchange is suppressed. We therefore expect the low-lying dressed states of the full circuit to have a large overlap with the corresponding bare product states, with each excitation mostly localized on a single qubit or coupler mode. However, in transmon arrays with insufficient detuning, the many-body eigenstates can delocalize over many bare states, pushing the device toward a chaotic regime~\cite{Berke2022spectators}. This delocalization has been studied using exact diagonalization of small transmon arrays within a fixed excitation-number sector~\cite{Berke2022spectators}, for a $2\times 4$ array using DMRG-X supplemented by shift-invert iterations~\cite{Lange2026DMRGX}, for a $5\times 5$ array using DMRG-X~\cite{Gonz2026DMRGX}, and for a $6\times6$ array using continuous unitary transformations~\cite{Pettersson2026}. DMRG-X has also been applied to fluxonium arrays with transmon couplers of up to 17 sites~\cite{Zwanenburg2026DMRGX}. Here, we use SIMBA to extend this analysis to an $11\times 7$ array composed of 77 transmon qubits interconnected by 136 tunable transmon couplers. We retain four energy levels for each qubit and three for each coupler, which yields a total Hilbert space dimension of $\sim 10^{111}$, far beyond the reach of exact diagonalization. As in Ref.~\cite{Gonz2026DMRGX}, the MPS and MPO are constructed by ordering the sites of the 2D array along a snake path.

The delocalization of a given mode $k$ is simulated in three steps. We first select a reference state, here the bare state $|1_k\rangle$ in which mode $k$ (qubit or coupler) is in its first excited state and all other modes are in their ground state. This product state has a bond dimension $\chi=1$ and serves as the initial state $|E^{(0)}\rangle$ of SIMBA. We then build the branch up to $\lambda = 1$, with an initial step size $\delta\lambda = 0.1$, a standard deviation threshold $\eta/2\pi = 30$~kHz and an overlap threshold $1-\delta = 0.95$. Ignoring avoided crossings smaller than the standard deviation $\eta$, the last state of the branch is the dressed state $|\bar{1}_k\rangle$ adiabatically connected to the reference state. Finally, we quantify the delocalization of this dressed state with two measures. Our objective here is not to draw general conclusions on the localization of transmon arrays, which depends strongly on the frequency allocation and on the calibration of the couplers, but to show the kind of information that SIMBA gives access to at this scale.

The first measure is the mean population of each bare mode $j$ in a dressed state, given by the expectation value in $|\bar{1}_k\rangle$ of the operator
\begin{equation}
    \hat{N}_j = \sum_{i_j=0}^{d_j-1} i_j \, |i_j\rangle\langle i_j|,
\end{equation}
where $d_j$ is the local dimension of mode $j$ and $|i_j\rangle$ is its $i_j$th bare energy eigenstate. In the absence of delocalization, the excitation would remain entirely in mode $k$, giving $\langle\hat{N}_k\rangle = 1$ and $\langle\hat{N}_j\rangle = 0$ for all $j \neq k$. The populations therefore indicate where in the array the excitation has spread.

The second measure is the inverse participation ratio (IPR)~\cite{Evers2008IPR,Lange2026DMRGX} 
\begin{equation}
    \operatorname{IPR}_k = \sum_n |\langle n|\bar{1}_k\rangle|^4,
\end{equation}
where the sum runs over all the bare states $|n\rangle$ of the system. A dressed state that coincides with a single bare state has $\operatorname{IPR}_k = 1$, whereas a state delocalized evenly over $N$ bare states has $\operatorname{IPR}_k = 1/N$. The inverse of the IPR thus estimates the number of bare states over which the dressed state extends, and any value below unity signals that the state has started to delocalize.

\begin{figure*}
    \centering
    \includegraphics[width=\textwidth]{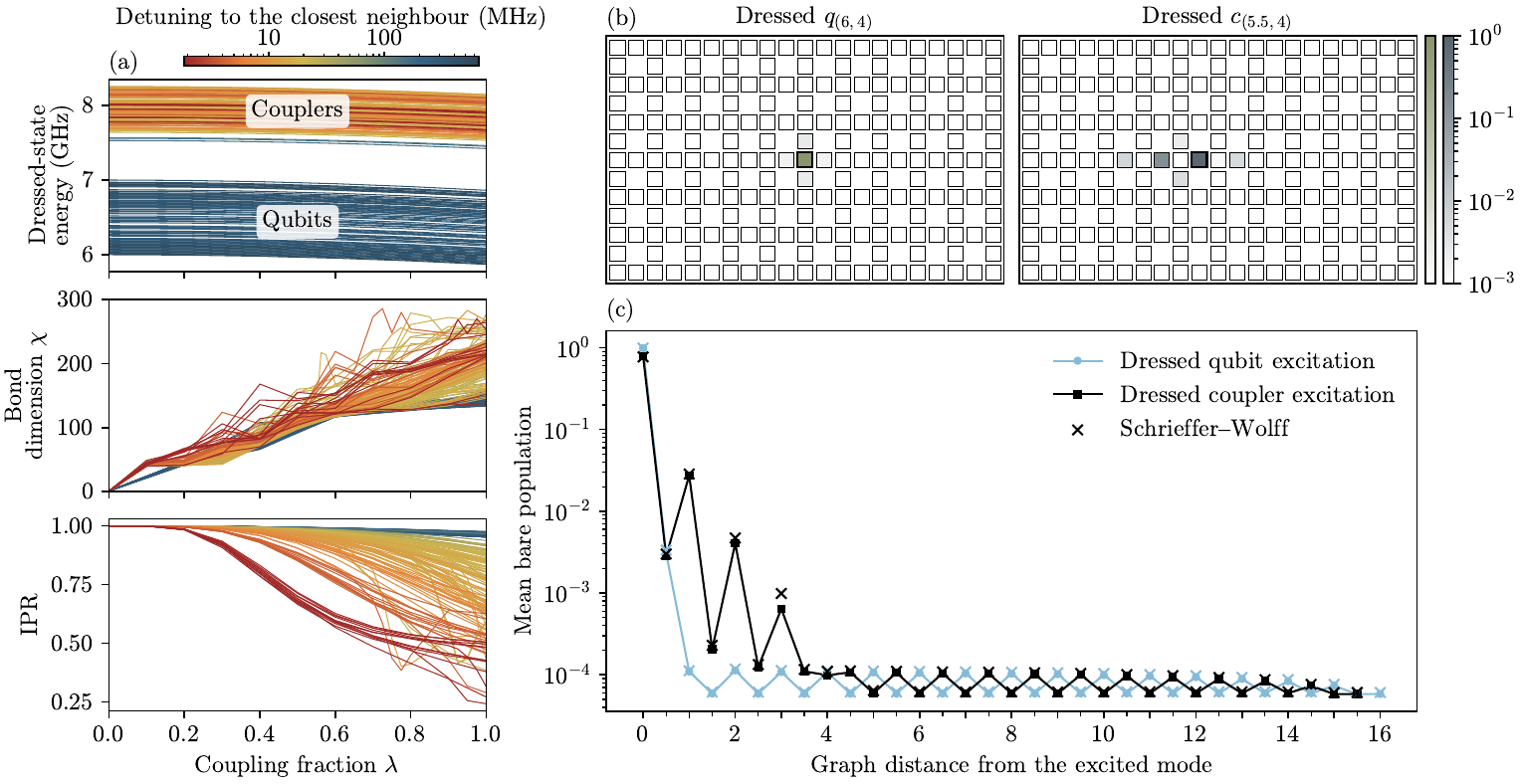}
    \caption{Dressed single-excitation states of an $11\times7$ transmon array (77 qubits and 136 couplers), obtained with SIMBA. Each state is followed from the bare state at $\lambda=0$ to the dressed state at $\lambda=1$. (a) Energy (top), bond dimension $\chi$ (middle), and inverse participation ratio (IPR, bottom) of the 213 single-excitation branches as a function of $\lambda$. Each line is one branch, coloured according to the detuning between the corresponding mode and the closest in frequency of the modes it is coupled to. (b) Bare state populations $\langle\hat{N}_j\rangle$ in the dressed states of the qubit $q_{(6,4)}$ (left) and of the coupler $c_{(5.5,4)}$ (right), both located at the centre of the array. Each square represents a mode. The modes are labelled by their column and row, a coupler having one half-integer coordinate since it sits midway between two qubits, see \cref{fig:5x5_sketch}. (c) Mean population as a function of the graph distance from the excited mode, in units of the qubit lattice spacing, averaged over all qubit states (blue) and all coupler states (black). Modes at integer distances are of the same kind as the excited mode, and modes at half-integer distances are of the other kind. The crosses show the prediction of second-order perturbation theory (\cref{app:2nd_order}). For the parameters used here, the qubit states remain localized on their qubit and its adjacent couplers, whereas the coupler states extend over the neighbouring couplers.}
    \label{fig:11x7_delocalization}
\end{figure*}

\Cref{fig:11x7_delocalization}(a) shows the energy (top panel), the bond dimension (middle panel) and the IPR (bottom panel) of every branch as a function of $\lambda$ obtained from SIMBA for each of the 213 single-excitation states of the device. Each curve is coloured according to the detuning between the corresponding mode and the closest in frequency of the modes it is coupled to, with red corresponding to small detunings and blue to large detunings. All branches reach $\lambda = 1$ while satisfying the variance and overlap criteria. Their bond dimension grows steadily with $\lambda$ but never exceeds $\chi \approx 300$, for a Hilbert space of dimension $\sim 10^{111}$.

For the experimentally relevant parameters considered here, qubits and couplers behave very differently. The IPR of the qubits remains close to one up to $\lambda = 1$, so that the dressed computational states stay localized on their bare counterparts. This follows directly from our frequency allocation, in which every qubit is detuned by about 1~GHz from its couplers and by at least 0.3~GHz from the neighbouring qubits, see the top panel (a). The couplers, in contrast, are each tuned to the frequency that minimizes the residual ZZ interaction of their qubit pair without constraints on the coupler-coupler detuning. With this calibration, their frequencies are concentrated in a narrow band, and neighbouring couplers can be detuned from each other by only a few MHz. We observe that their IPR decreases with $\lambda$, with smaller detunings leading to smaller IPRs (see the red coloured lines). Nearly degenerate couplers have an IPR below 0.5,  which implies that the corresponding dressed states have significant weight on more than two bare states. The same trend is visible in the bond dimension, which is largest for the coupler modes with the smallest detunings.

The populations $\langle\hat{N}_j\rangle$ provide a visual representation of these two behaviours. \Cref{fig:11x7_delocalization}(b) shows the population of the dressed states of a qubit and of a coupler located at the centre of the array. First, the population of the dressed qubit (left panel) has a strong overlap with the corresponding bare mode, but with a population of about $10^{-3}$ on each of the four neighbouring couplers, consistent with the dispersive estimate $(g_{qc}/\Delta_{qc})^2 \sim 10^{-3}$. It has no visible weight beyond these neighbouring couplers. In contrast, the dressed state of the coupler (right panel) extends over several of the surrounding couplers. These observations are in agreement with Ref.~\cite{Gonz2026DMRGX}, which used DMRG-X to compute this delocalization on a $5\times5$ transmon array, with interleaved transmon couplers. Following Ref.~\cite{Gonz2026DMRGX}, we plot the population as a function of distance from the excited mode, averaged over all the modes located at the same distance. However, we use the graph distance instead of the Manhatten distance. The graph distance is the length of the shortest path connecting two modes through qubit--coupler couplings, one coupling being a distance one half. Two neighbouring qubits are thus at a distance of one, and a qubit and one of its couplers at a distance of one half. As a result, the modes at integer distances from the excited mode are of the same kind as that mode, and those at half-integer distances are of the other kind.

The different behaviour of the qubits and of the couplers can be understood from the effective coupling between modes of the same kind. Two neighbouring qubits are coupled both directly and through their shared coupler, leading to interference which can be adjusted to suppress the effective qubit-qubit interaction. In the same way, two couplers adjacent to the same qubit are coupled both by their stray coupling and through that qubit. However, there is no fine tuning to suppress the resulting effective coupler-coupler interaction. To see this more clearly, we perform a second-order Schrieffer--Wolff transformation and obtain the total coupling between two neighbouring qubits~\cite{Yan2018Coupler},
\begin{equation}
    \tilde{g}_{q_1q_2} = g_{q_1q_2} + \frac{g_{q_1c}g_{q_2c}}{2}\left(\frac{1}{\Delta_{q_1c}} + \frac{1}{\Delta_{q_2c}} - \frac{1}{\Sigma_{q_1c}} - \frac{1}{\Sigma_{q_2c}}\right),
\end{equation}
where $\Delta_{q_ic} = \omega_{q_i} - \omega_c$ and $\Sigma_{q_ic} = \omega_{q_i} + \omega_c$. Since the couplers lie above the qubits in frequency, the coupler-mediated term is negative and opposes the direct coupling $g_{q_1q_2}$. At the coupler frequencies that minimize the ZZ interaction, the two contributions nearly cancel. Combined with the requirement that neighbouring qubits are detuned by at least 0.3~GHz, the mixing between them, of order $(\tilde{g}_{q_1q_2}/\Delta_{q_1q_2})^2$, is therefore negligible, which explains why a dressed qubit excitation remains confined to the qubit and its adjacent couplers. Applying the same transformation to pairs of couplers $c_1$ and $c_2$ adjacent to the same qubit $q$ gives the effective coupler-coupler interaction
\begin{equation}
    \tilde{g}_{c_1c_2} = g_{c_1c_2} + \frac{g_{qc_1}g_{qc_2}}{2}\left(\frac{1}{\Delta_{c_1q}} + \frac{1}{\Delta_{c_2q}} - \frac{1}{\Sigma_{c_1q}} - \frac{1}{\Sigma_{c_2q}}\right),
\end{equation}
where $\Delta_{c_iq} = \omega_{c_i} - \omega_q$ and $\Sigma_{c_iq} = \omega_{c_i} + \omega_q$. Here, the mediated term is positive, adding to the stray coupling and yielding $\tilde{g}_{c_1c_2}/2\pi \sim 5$~MHz. This value is comparable to the detuning between neighbouring couplers, so that the mixing $(\tilde{g}_{c_1c_2}/\Delta_{c_1c_2})^2$ is no longer small. It is of order $10^{-2}$ for detunings of a few tens of MHz, in line with the population found on the nearest couplers in \cref{fig:11x7_delocalization}(c), and it becomes of order one for the nearly degenerate couplers, which are those with the lowest IPR, see the dark red lines in panel (a).

The crosses in \cref{fig:11x7_delocalization}(c) show the prediction of the second-order perturbation theory developed in \cref{app:2nd_order}. It reproduces the SIMBA results for the qubit at all distances, and for the coupler up to small deviations at distances of two and three, where the near-degeneracy of the couplers makes higher-order processes more important. The plateau observed beyond a distance of one for the qubits and of five for the couplers is a consequence of the counter-rotating terms. In every dressed state, these terms give each mode a population of order $(g_{ij}/\Sigma_{ij})^2$ with $\Sigma_{ij} = \omega_i + \omega_j$, from each of its neighbours, independently of its distance to the excited mode.

These observations should not be read as general statements about transmon arrays. The delocalization we observe depends strongly on the parameters of the system, and a different choice of coupler frequencies would lead to different results. This example nevertheless illustrates that SIMBA yields, at a moderate computational cost, the dressed states of a system of more than two hundred modes,  agreeing with second-order perturbation theory where mixing is weak and extending beyond it for the nearly degenerate couplers. Each branch was computed on two cores of an Apple M2 Ultra processor. A qubit branch took about one hour (2 core-hours), while the median time for a coupler branch was four hours (8 core-hours), with up to 48 hours for the most strongly delocalized ones. This example remains accessible to conventional methods as single-excitation dressed states can be estimated perturbatively or, within the rotating-wave approximation, obtained by exact diagonalization of the 213-dimensional single-excitation subspace. In the next subsection, we turn to the ZZ interaction, which requires at least two-excitation dressed states and kHz accuracy on energies of order 10~GHz.

\subsection{ZZ interaction with spectators}
\label{sec:zz_results}

The second quantity of interest is the ZZ interaction between neighbouring qubits. As mentioned earlier, each coupler is tuned to minimize this interaction within its isolated qubit-coupler-qubit subsystem. On the full chip, however, these subsystems are not isolated and interact with the surrounding modes, which we refer to as spectators. The residual ZZ interaction can then deviate from its calibrated value. To quantify these deviations, we extend the ZZ interaction of the isolated three-mode subsystem given by \cref{eq:ZZ_isolated} to
\begin{equation}
    \zeta(\boldsymbol{s}) = \bar{E}_{110,\boldsymbol{s}} - \bar{E}_{010,\boldsymbol{s}} - \bar{E}_{100,\boldsymbol{s}} + \bar{E}_{000,\boldsymbol{s}},
    \label{eq:zz_full}
\end{equation}
where $\boldsymbol{s} \in \{0,1\}^{S}$ is a bit string specifying which of the $S$ spectators are excited, their configuration being held fixed in all four dressed energies. Setting $\boldsymbol{s} = \boldsymbol{0}$ does not reproduce the isolated three-mode result, since even with all the other modes in their ground state, the four dressed energies are renormalized by their interaction with the rest of the chip.

We use SIMBA to evaluate $\zeta(\boldsymbol{s})$, with particular attention to the influence of excitations in nearby spectators. Each value of $\zeta(\boldsymbol{s})$ requires the energies of four dressed states, each obtained from its own branch. For a given $\bar{E}_{q_1q_20_c,\boldsymbol{s}}$, we initialize SIMBA with the bare state $|q_1 q_2 0_c,\boldsymbol{s}\rangle$, in which the two qubits are in states $q_1$ and $q_2$, their shared coupler is in its ground state, and the spectators are in the configuration $\boldsymbol{s}$. As in the previous example, this bare state is a product state with bond dimension $\chi = 1$, and the branch is built up to $\lambda = 1$. We keep the overlap threshold $1-\delta = 0.95$ of \cref{sec:delocalization} but tighten the standard deviation threshold to $\eta/2\pi = 5$~kHz, which sets the accuracy of the dressed energies as discussed below. The dressed energy is then obtained as the expectation value of the Hamiltonian,
\begin{equation}
    \bar{E}_{q_1q_20_c,\boldsymbol{s}} = \langle\overline{q_1q_20_c,\boldsymbol{s}}|\hH^{(\lambda=1)}|\overline{q_1q_20_c,\boldsymbol{s}}\rangle,
\end{equation}
in the final state $|\overline{q_1q_20_c,\boldsymbol{s}}\rangle$ obtained from SIMBA. Since the final state is not an exact eigenstate but an approximation with an energy standard deviation of at most $\eta$, this dressed energy carries an error. To understand this error, we write the state as $|\psi\rangle = \sqrt{1-\epsilon^2}|E_1\rangle + \epsilon|E_2\rangle$, where $|E_1\rangle$ is the exact eigenstate we are tracking and $|E_2\rangle$ is the closest eigenstate of $\hH$ with which it can hybridize. The error on the energy is then $\delta E = \epsilon^2\Delta$, where $\Delta = |E_1-E_2|$. The variance of such a state is given by $\operatorname{Var}(\hH,|\psi\rangle) = \epsilon^2(1-\epsilon^2)\Delta^2 \approx \epsilon^2\Delta^2$. The variance criterion therefore imposes $\epsilon^2\Delta^2 \le \eta^2$, which gives $\delta E \le \eta^2/\Delta$. For a gap $\Delta/2\pi = 10$~MHz and $\eta/2\pi = 5$~kHz, it gives $\delta E/2\pi \leq 2.5$~Hz. The error on $\zeta(\boldsymbol{s})$, which combines four dressed energies, is then at most $10$~Hz.

\begin{figure*}
    \centering
    \includegraphics[width=0.75\textwidth]{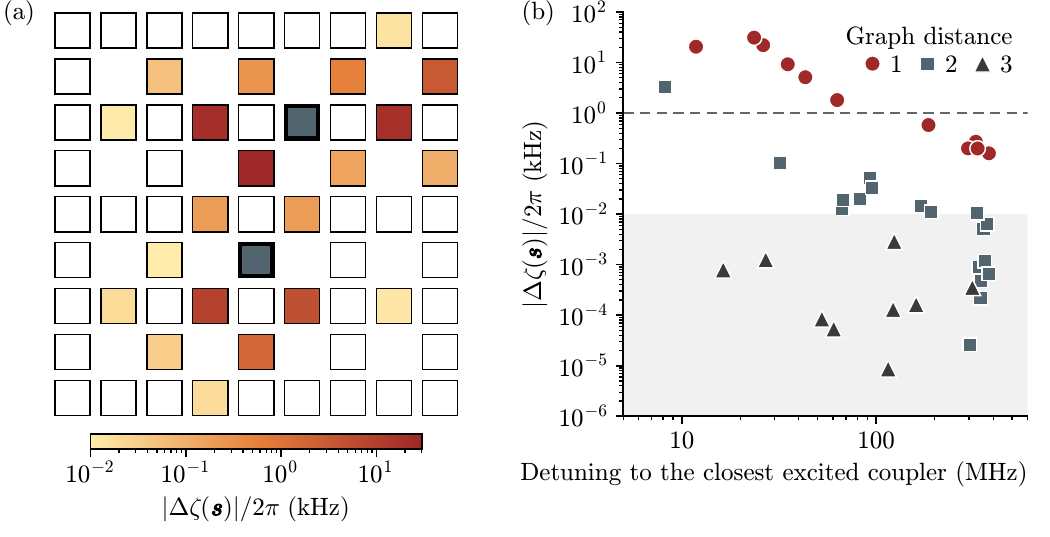}
    \caption{Shift of the ZZ interaction induced by two coupler excitations in the $5\times5$ array. The couplers $c_{(3,3.5)}$ and $c_{(3.5,2)}$ are in their first excited state and all other spectators in their ground state, and $\Delta\zeta(\boldsymbol{s}) = \zeta(\boldsymbol{s}) - \zeta(\boldsymbol{0})$ is the resulting change in the ZZ interaction of each pair of neighbouring qubits. (a) Layout of the array as in \cref{fig:5x5_sketch}. Each coupler is coloured according to $|\Delta\zeta(\boldsymbol{s})|/2\pi$ for the pair of qubits it connects, and shifts below 10~Hz are not shown. The two excited couplers are shown in dark grey with a thick outline. (b) $|\Delta\zeta(\boldsymbol{s})|/2\pi$ for each pair as a function of the detuning between the bare frequencies of its coupler and of the closest excited coupler, with the marker giving the graph distance between these two couplers, as in \cref{fig:11x7_delocalization}(c). The dashed line marks 1~kHz, and the shaded region corresponds to shifts below 10~Hz, the estimated bound on the numerical error. The largest shifts occur for pairs whose coupler shares a qubit with an excited coupler and is close to it in frequency.}
    \label{fig:delta_zz}
\end{figure*}

Using SIMBA, we compute the ZZ interaction of every pair of neighbouring qubits with the couplers $c_{(3,3.5)}$ and $c_{(3.5,2)}$ in their first excited state and all other spectators in their ground state. The results are illustrated for a  $5\times5$ array in \cref{fig:delta_zz}. The relevant states for this computation contain up to four excitations, two in the pair of qubits and two in the excited couplers, whereas those of \cref{sec:delocalization} contain a single excitation. To limit the truncation error, we retain six energy levels for every qubit and coupler. 
The total Hilbert space dimension is then $\sim 10^{50}$. The coupling strengths are the same as in the previous subsection, and the qubit frequencies are given in those of the central $5\times5$ block of \cref{tab:frequencies}.

With all the spectators in their ground state, the ZZ interaction of each pair is already slightly renormalized with respect to its value in the isolated subsystem. To isolate the effect of the coupler excitations, we compute the change $\Delta\zeta(\boldsymbol{s}) = \zeta(\boldsymbol{s}) - \zeta(\boldsymbol{0})$ for every pair of neighbouring qubits. This change acts as a miscalibration of the coupler of the pair, induced by excitations of modes to which the pair is not directly connected. \Cref{fig:delta_zz} shows $|\Delta\zeta(\boldsymbol{s})|$ as a function of the graph distance between the coupler of the pair and the closest excited coupler, and of the detuning between these two couplers.

We find that the presence of only two coupler excitations in the lattice shifts the ZZ interaction of several other pairs by up to 30~kHz. Such spectator-induced shifts produce coherent, correlated phase errors that degrade two-qubit gates~\cite{Krinner2020spectators,Cai2021spectators} and are particularly harmful for quantum error correction~\cite{Krinner2020spectators}. These large shifts follow a simple rule: they occur only for pairs whose coupler is both adjacent to an excited coupler and nearly resonant with it. For the parameters of this example, at distance one the shift grows as the detuning decreases, from below 1~kHz for detunings of several hundred MHz to tens of kHz for detunings of 10~MHz. At distance two, only a coupler detuned by less than 10~MHz from the excited one is shifted by a few kHz, and at distance three no pair is visibly affected.

This rule follows from the delocalization discussed in \cref{sec:delocalization}. The ZZ interaction of a pair depends on the state of its own coupler, and the excitation of a coupler spreads over the neighbouring couplers that are close to it in frequency. A pair is therefore miscalibrated to the extent that its coupler carries part of a neighbouring excitation. This has a direct design implication. Calibrating each coupler independently to minimize the ZZ interaction of its pair leaves the coupler frequencies in a narrow band, with neighbouring couplers nearly degenerate. A frequency allocation that also constrains the coupler--coupler detuning could help suppress this effect. Which pairs are affected is specific to the parameters used here, but we expect the mechanism to be generic to tunable-coupler architectures in which couplers can be excited, as we show in \cref{sec:driven} for readout.

We stress that computing $\zeta(\boldsymbol{s})$ requires four dressed states containing up to four excitations, two of them in couplers, whose branches are the most difficult to track (see \cref{sec:delocalization}). SIMBA resolves the resulting shifts with an error of at most 10~Hz, three orders of magnitude below the kHz-scale effects of interest.

\section{Floquet SIMBA}
\label{sec:driven}

Transmon readout relies on driving a resonator coupled to the transmon \cite{Blais2021}. In the dispersive regime, the measurement fidelity is predicted to increase with the drive amplitude. Experimentally, this trend is observed up to a critical drive amplitude beyond which the fidelity starts decreasing and the quantum non-demolition character of the readout is lost~\cite{Boissonneault2008, Boissonneault2009, Verney2019, Lescanne2019, Petrescu2020, Hanai2021, Sank2016mist, Walter2017readout, Shillito2022Ionization, Cohen2023, Khezri2023mist, Dumas2024Ionization, Wang2025exp, Fechant2025exp, Xia2025-tj, Dai2026, Connolly2025multimode_exp}. The cause of this breakdown is multi-photon resonances where multiple drive photons can cause a transition between remote states of the qubit,  the same phenomenology as the ionization of highly excited hydrogen atoms in strong microwave fields \cite{Breuer1989}. In the superconducting qubit literature, this phenomenon is referred to as measurement-induced state transitions (MIST), drive-induced unwanted state transitions (DUST),  and ``ionization''. Predicting the drive amplitude at which these resonances occur is difficult, because the resonance conditions involve the ac-Stark-shifted qubit energies, which can depend non-perturbatively on the drive amplitude. Floquet branch analysis~\cite{Cohen2023, Dumas2024Ionization}, where the drive is accounted for non-perturbatively, has successfully been used to predict critical drive amplitudes in experiments \cite{Dumas2024Ionization, Fechant2025exp, Dai2026, Wang2025exp}. These tools have also been generalized to predict MIST in multi-mode systems~\cite{Singh2025MIST, Hoyau2026MIST}. However, because the construction of Floquet branches usually relies on exact diagonalization, only systems with a few modes can be studied. Here we show that SIMBA extends the Floquet branch analysis far beyond the reach of exact diagonalization.

\subsection{Floquet branch analysis}

We focus on the semiclassical Floquet branch analysis of Ref.~\cite{Dumas2024Ionization}, which identifies the resonances responsible for unwanted qubit-state transitions. In the semiclassical approximation, the readout resonator is replaced by a classical drive acting directly on the transmon, so that the dispersive readout of a single transmon is described by the Hamiltonian
\begin{equation}
    \hH_{\varepsilon_q}(t) = \hH_q + \varepsilon_q\cos(\omega_d t)\hn_q,
    \label{eq:Floquet_H}
\end{equation}
where $\hH_q$ is given by \cref{eq:H_transmon_i}, 
$\omega_d$ is the drive frequency, and $\varepsilon_q$ the drive amplitude. In this model, the drive amplitude is related to the mean photon number $\bar n_r$ in the readout resonator by $\varepsilon_q = 2g_r\sqrt{\bar n_r}$, where $g_r$ is the resonator-transmon coupling strength~\cite{Cohen2023,Dumas2024Ionization}. 
This Hamiltonian is time periodic with period $T = 2\pi/\omega_d$ and can be studied with the tools of Floquet theory~\cite{Grifoni1998}.

The central objects of this analysis are the drive-amplitude-dependent Floquet modes $|i_q[\varepsilon_q]\rangle$, defined as the eigenvectors of the one-period propagator under $\hH_{\varepsilon_q}(t)$ with eigenvalues $e^{-i\epsilon_{i_q}[\varepsilon_q]T}$, where $\epsilon_{i_q}[\varepsilon_q]$ are the Floquet quasienergies. At zero drive, the Floquet modes coincide with the transmon eigenstates, $|i_q[\varepsilon_q=0]\rangle \equiv |i_q\rangle$. Starting from these undriven states, the Floquet modes at non-zero $\varepsilon_q$ are labelled by adiabatically increasing the drive amplitude, and hence the mean photon number. The collection of Floquet modes $B_{i_q} = \{|i_q[\varepsilon_q]\rangle\}_{\varepsilon_q \geq 0}$ obtained in this way starting from the bare state $|i_q\rangle$ is referred to as a branch, and represents a transmon state dressed by the drive photons populating the resonator. This adiabatic labelling is precisely what SIMBA performs, except that here Floquet modes are connected across drive amplitudes $\varepsilon_q$ rather than eigenstates across coupling strengths $\lambda$.

To use SIMBA, we first express the Floquet problem as a time-independent problem. This is achieved in Shirley space~\cite{Shirley1965, Sambe1973, Sahoo2019FloquetDMRG}, which is obtained by writing the Schrödinger equation in the frequency domain. In the time domain, the Schrödinger equation admits particular solutions of the form $|\psi_{i_q}(t)\rangle = e^{-i\epsilon_{i_q}t}|\phi_{i_q}(t)\rangle$, called Floquet states, where $\epsilon_{i_q}$ is the quasienergy and $|\phi_{i_q}(t)\rangle = |\phi_{i_q}(t+T)\rangle$ is the time-periodic Floquet mode, which coincides at $t = 0$ with the mode introduced above, $|\phi_{i_q}(0)\rangle = |i_q[\varepsilon_q]\rangle$. Expanding the Hamiltonian and Floquet modes in Fourier components,
\begin{equation}
    \begin{aligned}
        \hH_{\varepsilon_q}(t) &= \hH_q + (\varepsilon_q/2)(e^{i\omega_d t} + e^{-i\omega_d t})\hn_q, \\
        |\phi_{i_q}(t)\rangle &= \sum_m e^{im\omega_d t}|\phi_{i_q,m}\rangle,
    \end{aligned}
\end{equation}
and substituting these expansions into the Schrödinger equation yields
\begin{equation}\label{eq:infty_replica}
    \begin{split}
    &(\hH_q + m\omega_d)|\phi_{i_q,m}\rangle + \frac{\varepsilon_q}{2}\hn_q\left(|\phi_{i_q,m+1}\rangle + |\phi_{i_q,m-1}\rangle\right)\\ 
    &\qquad\qquad
    = \epsilon_{i_q}|\phi_{i_q,m}\rangle,
    \end{split}
\end{equation}
an infinite set of equations indexed by $m \in \mathbb{Z}$, in which the drive couples neighbouring Fourier components. These equations take the form of a time-independent eigenvalue equation in an enlarged Hilbert space, in which the Fourier index $m$ labels the states $|m\rangle$ of an auxiliary mode, which we call the drive mode, with
\begin{equation}
    \begin{aligned}
        \hH_d &= \omega_d \sum_{m\in\mathbb{Z}} m\,|m\rangle\langle m|, \\
        \cos\hat{\varphi}_d &= \frac{1}{2}\sum_{m\in\mathbb{Z}} \left(|m\rangle\langle m-1| + |m-1\rangle\langle m|\right).
    \end{aligned}
    \label{eq:def_of_H_and_cos}
\end{equation}
In this enlarged space, solving \cref{eq:infty_replica} is equivalent to finding the eigenstates
of the Shirley Hamiltonian
\begin{equation}
    \hat{\mathcal{H}}_{\varepsilon_q} = \boldsymbol{1}_d\otimes\hH_q + \hH_d\otimes\boldsymbol{1}_q
    + \varepsilon_q\cos\hat{\varphi}_d\otimes\hn_q,
    \label{eq:Shirley_H}
\end{equation}
whose eigenvectors $\sum_m |m\rangle\otimes|\phi_{i_q,m}\rangle$ encode the Floquet modes. Shifting all Fourier components by an integer $k$ maps an eigenvector with eigenvalue $\epsilon_{i_q}$ onto one with eigenvalue $\epsilon_{i_q}+k\omega_d$. Each Floquet mode thus appears as a ladder of copies spaced by $\omega_d$, known as replicas. At $\varepsilon_q=0$, the replicas of $|i_q\rangle$ are the product states $|m\rangle\otimes|i_q\rangle$, and we label each replica by this value of $m$.

Since the Shirley Hamiltonian is time independent, SIMBA can be applied to compute the Floquet branches. We truncate the infinite-dimensional replica space such that $- N \leq m \leq M$, where $N$ and $M$ are respectively the maximum number of drive photons the transmon can absorb and emit. In the infinite-dimensional limit, all the replicas $|m\rangle$ are gauge equivalent. We therefore track the replica associated with $m = 0$ and take $N$ and $M$ large enough to render truncation errors negligible. In practice, the driven transmon and the drive mode require local Hilbert spaces much larger than those of the other modes, which slows down the local updates of the MPS. To avoid this, we choose the dimensions of these two modes to be powers of two and use the quantics representation~\cite{Oseledets2010Quantics, Khoromskij2011Quantics}, as was done for the simulation of transmon readout in Ref.~\cite{Moulinas2026Lindblad}. The idea is to write the index $k$ of a level of a mode of dimension $d = 2^p$ in binary form,
\begin{equation}
    k = 2^{p-1}k_1 + 2^{p-2}k_2 + \dots + k_p, \qquad k_i \in \{0,1\},
    \label{eq:quantics}
\end{equation}
and to treat the bits $k_i$ as separate sites of the MPS, i.e., $\ket{k} \to \ket{k_1} \otimes \dots \otimes \ket{k_p}$. The single tensor of physical dimension $2^p$ is then replaced by $p$ tensors of physical dimension two. This representation reduces the number of parameters describing the mode from $\mathcal{O}(2^p\chi^2)$ to $\mathcal{O}(p\chi_q^2)$, where $\chi_q$ is the bond dimension between the $p$ tensors.

In the multi-mode case and using the above semiclassical approximation, the readout of a single qubit $q$ of the lattice is described by the Hamiltonian of \cref{eq:H_transmon_i,eq:7x7}, with a drive term acting only on that qubit
\begin{equation}
    \hH_{\varepsilon_q}(t) = \sum_i \hH_i + \sum_{i<j}J_{ij}\hn_i\hn_j + \varepsilon_q\cos(\omega_d t)\hn_q.
\end{equation}
Moving to Shirley space, the Hamiltonian then reads
\begin{equation}
    \hat{\mathcal{H}}_{\varepsilon_q} = \sum_i \hH_i + \sum_{i<j}J_{ij}\hn_i\hn_j + \hH_d + \varepsilon_q\cos\hat{\varphi}_d\,\hn_q,
\end{equation}
with $\hH_d$ and $\cos\hat{\varphi}_d$ the drive-mode operators defined in \cref{eq:def_of_H_and_cos}, and where identity operators on the remaining modes are implied. Two kinds of dressing are now at play when applying SIMBA. As discussed in the previous section, the static couplings $J_{ij}$ dress the bare modes of the chip, while the drive further dresses these static states into Floquet modes. Following Ref.~\cite{Hoyau2026MIST}, we keep track of both by reintroducing the adiabatic parameter $\lambda$ in front of the static interaction term
\begin{equation}
    \hat{\mathcal{H}}_{\varepsilon_q}^{(\lambda)} =  \sum_i \hH_i + \lambda\sum_{i<j}J_{ij}\hn_i\hn_j + \hH_d + \varepsilon_q\cos\hat{\varphi}_d\,\hn_q,
\end{equation}
so that $\lambda$ switches on the static couplings and $\varepsilon_q$ switches on the drive. In the rest of the paper, the branches are built in two stages, following the ``coupling-first'' prescription of Ref.~\cite{Hoyau2026MIST}. Starting from a bare state, we first increase $\lambda$ from $0$ to $1$ at $\varepsilon_q = 0$, which yields the corresponding dressed state of the undriven chip exactly as in the previous section. We then increase $\varepsilon_q$ adiabatically from $0$ to its final value at fixed $\lambda = 1$, again using SIMBA on the Shirley Hamiltonian, to obtain the Floquet branch.

The Floquet branches track how the transmon states evolve as the drive amplitude increases. A multi-photon resonance occurs when a branch becomes degenerate with another branch, modulo $\omega_d$, and appears in the quasienergy spectrum as an avoided crossing. At such a crossing, the two modes hybridize, so that a branch followed adiabatically through it takes on the character of the other mode. This change of character is the signature of a measurement-induced transition, both for a single transmon~\cite{Dumas2024Ionization} and in multi-mode systems~\cite{Hoyau2026MIST,Singh2025MIST}. In Shirley space, quasienergies no longer need to be reduced modulo $\omega_d$: a resonance involving $|m'|$ drive photons appears as a near-degeneracy between the tracked branch, which we follow in the $m=0$ replica, and a state in the replica $m'$, and therefore as an ordinary avoided crossing in the spectrum of the static Hamiltonian $\hat{\mathcal{H}}_{\varepsilon_q}$.

Since these are ordinary avoided crossings of a static Hamiltonian, the discussion of \cref{sec:avoided_crossings} applies directly, with the drive amplitude $\varepsilon_q$ in place of $\lambda$ and the operator $\hn_q\cos\hat{\varphi}_d$ in place of $\hH_\mathrm{int}$. However, because the transmon Hamiltonian is unbounded, its quasienergy spectrum contains avoided crossings with arbitrarily small gaps~\cite{Hone1997}, and their number grows rapidly in multi-mode systems, where the density of states is much larger. Not all of them can be resolved, nor should they be when comparing to experimental results. Indeed, a crossing with gap $\Delta_{\mathrm{ac}}$ is traversed adiabatically during a readout pulse only if the drive amplitude varies slowly enough, the probability of a diabatic passage being given by the Landau--Zener formula $P = \exp(-\pi\Delta_{\mathrm{ac}}^2/2v)$, where $v$ is the rate at which the two quasienergies approach each other. In exact-diagonalization studies, such gaps are discarded through the choice of the step $\delta\varepsilon_q$ by which the drive amplitude is increased in the construction of the Floquet branch~\cite{Dumas2024Ionization}. In SIMBA, this role is played by the threshold $\eta$, which discards all crossings with $\Delta_{\mathrm{ac}} < 2\eta$ and can thus be chosen, e.g., from the time scale of the readout pulse, while the step is adapted automatically along the branch.

For the avoided crossings that are resolved, the orthogonal state of \cref{eq:orthogonal} provides information needed to characterize the gap. Once refined into an eigenstate of $\hat{\mathcal{H}}_{\varepsilon_q}$, the orthogonal state becomes the partner Floquet mode involved in the avoided crossing. Its weight on the different replicas gives the number of drive photons involved while its populations $\langle\hat{N}_j\rangle$ on the bare modes identify the spectator modes that take part in the transition. Finally, the energy difference between the two branches gives the size of the gap $\Delta_{\mathrm{ac}}$, and hence the probability that the transition actually occurs for a given pulse.

\subsection{Results}
\label{sec:floquet_results}

\begin{figure*}
    \centering
    \includegraphics[width=\textwidth]{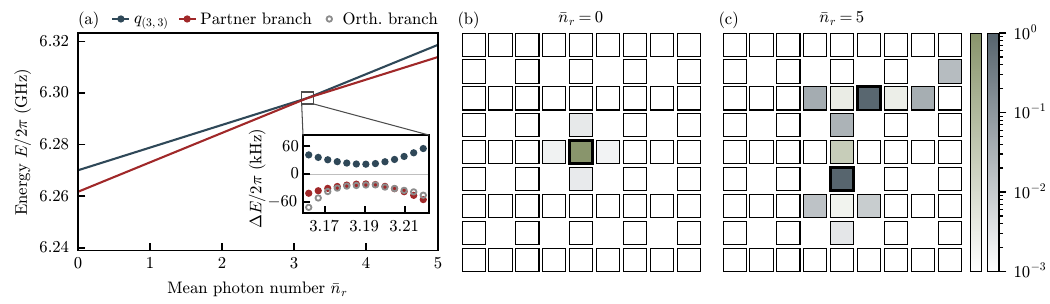}
    \caption{Readout of the central qubit $q_{(3,3)}$ of the $5\times5$ array [highlighted by the thick outline in panel (b)]. The drive acts only on $q_{(3,3)}$, with an amplitude $\varepsilon_q = 2g_r\sqrt{\bar n_r}$ set by the mean photon number $\bar n_r$ in its readout resonator, and the Floquet branch starts from the dressed state with $q_{(3,3)}$ in its first excited state and all other modes in their ground state. (a) Energy of this branch (blue) and of its partner branch (red) as a function of $\bar{n}_r$. The two branches go through an avoided crossing near $\bar{n}_r \simeq 3.19$, enlarged in the inset, where each symbol is one step of SIMBA. In the inset, the energies are shown relative to the mean energy $E_{\text{mean}}(\bar{n}_r) = [E_{q_{(3,3)}}(\bar{n}_r) + E_{\text{partner}}(\bar{n}_r)]/2$ of the branch and its partner, $\Delta E = E - E_{\text{mean}}$. The open circles show the orthogonal branch obtained from \cref{eq:orthogonal}, which coincides with the partner branch at the avoided crossing. The minimal separation between the two branches gives a gap of about $45$~kHz. (b) Bare populations of the qubits and couplers in the Floquet state at $\bar{n}_r = 0$, where the excitation is localized on the measured qubit. (c) Same populations at $\bar{n}_r = 5$, after the avoided crossing, where the excitation has been transferred to the couplers $c_{(3,3.5)}$ and $c_{(3.5,2)}$ [highlighted by the thick outlines in panel (c)]. The green and grey colour scales correspond to the qubits and to the couplers, respectively, and populations below $10^{-3}$ are not shown.} 
    \label{fig:readout_figure}
\end{figure*}

We consider the readout of the qubit $q_{(3,3)}$ located at the centre of the $5\times5$ array defined in \cref{tab:frequencies}. The drive frequency is set to $\omega_d/2\pi = 9.45$~GHz and we fix the resonator-transmon coupling strength at $g_r/2\pi = 150$~MHz, which sets the relation between the drive amplitude and the mean resonator photon number. Moreover, because a driven qubit can explore states well above the top of its cosine potential well~\cite{Lescanne2019, Verney2019, Shillito2022Ionization, Cohen2023, Dumas2024Ionization}, we keep the 32 lowest levels of the measured qubit. We retain four levels for each of the other qubits and three for each coupler, as drive-induced transitions in undriven spectator modes typically involve few levels \cite{Hoyau2026MIST}. The drive mode of the Shirley space is truncated to $-N \leq m \leq M$ with $N = 25$ and $M = 6$, which also amounts to 32 levels. In practice, we find that this asymmetric truncation is preferable for low-energy states of the system, which can absorb many drive photons but emit only a few. The total Hilbert space of the driven $5\times5$ array then has dimension $32^2\times4^{24}\times3^{40}\sim10^{36}$. The measured qubit and the drive mode, both of dimension 32, are represented in the quantics form of \cref{eq:quantics} with $p = 5$. The Floquet branches are computed with an energy standard deviation threshold $\eta/2\pi = 20$~kHz and an overlap criterion $1-\delta = 0.95$. The initial step size is $\delta\lambda = 0.1$ for the static dressing and $\delta\varepsilon_q/2\pi = 10$~MHz for the drive amplitude.

\Cref{fig:readout_figure} shows the Floquet branch for the bare state with one excitation in this measured qubit and all the other modes in their ground state. Following the coupling-first prescription, the branch is first built using SIMBA from $\lambda = 0$ to $\lambda = 1$ in the absence of drive. The resulting dressed state is shown in \cref{fig:readout_figure}(b) where we observe that the excitation is mostly localized on $q_{(3,3)}$, with a small weight on each of its four couplers, as expected from the weak qubit delocalization found in \cref{sec:delocalization}. The Floquet branch is then built, starting from the dressed state obtained at $\lambda=1$. As the drive amplitude (or equivalently the mean photon number) increases, the energy of the branch first varies smoothly, which reflects the ac-Stark shift, see the blue line and symbols in \cref{fig:readout_figure}(a). Near $\bar{n}_r \simeq 3.19$, the system reaches a resonance and the overlap criterion of \cref{eq:overlap_criteria} is no longer satisfied with the initial step size $\delta\varepsilon_q$. At that point, the step is refined until the criterion is met again, and the method captures the avoided crossing.

To characterize this avoided crossing, we extract the orthogonal branch from \cref{eq:orthogonal} (open circles), which matches the true partner branch responsible for the avoided crossing (red line and symbols). This partner branch has both couplers $c_{(3,3.5)}$ and $c_{(3.5,2)}$ excited and belongs to the replica $m=-1$, indicating that the resonance is a single-photon process. The two branches exchange their character at the crossing, and their minimal separation gives the gap $\Delta_{\rm ac}/2\pi \simeq 45$~kHz. This gap exceeds $2\eta$, which explains why the crossing is resolved and the branch follows the adiabatic state. A narrower crossing, with a gap below this resolution, would instead be passed diabatically, as explained in \cref{sec:avoided_crossings}.

Beyond the avoided crossing, the populations of the branch are those of the partner branch involved in the transition. For example, at $\bar{n}_r = 5$, the population of the measured qubit has dropped, while the two couplers $c_{(3,3.5)}$ and $c_{(3.5,2)}$ carry populations close to one,  see \cref{fig:readout_figure}(c). Several other couplers also carry a small population. This is explained by the delocalization discussed in \cref{sec:delocalization}. The dressed states of these two couplers extend over the neighbouring couplers, so that an excitation transferred to them is partly shared with these neighbours. These coupler excitations have an important consequence. The couplers were tuned to minimize the ZZ interaction in their ground state, and this calibration no longer holds once they are excited, as shown in \cref{fig:delta_zz} for this same configuration.

For the parameters of this system, we found that this process, in which two couplers that are not necessarily connected to the measured qubit are excited, is common. Other choices of the drive frequency $\omega_d$ lead to the same type of single-photon resonance, involving different couplers, at a different drive amplitude and with a different size of gap. These observations nevertheless remain tied to the specific parameters chosen for the system, and other choices may lead to different results. The purpose of this example is to show that SIMBA locates a multi-mode transition, measures its gap and identifies the modes involved, without prior knowledge of the partner state.

\section{Conclusion}
\label{sec:conclusion}

We have introduced SIMBA, a method that computes the dressed eigenstates connected to chosen bare states in large superconducting circuits. It follows each eigenstate as the interactions are gradually turned on, using at every step the state and energy from the previous step to target the next eigenstate with a shift-invert MPS calculation. Expressing the Floquet problem in Shirley space extends the same construction to periodically driven circuits.

We illustrated the method on arrays of transmon qubits connected by tunable transmon couplers, with examples addressing the difficulties listed in the introduction. In an $11\times7$ array of 77 qubits and 136 couplers, with a Hilbert space of dimension $\sim10^{111}$, SIMBA followed all 213 single-excitation states with a bond dimension below about 300, and identified which dressed states remain localized and which spread over several modes. In a $5\times5$ array with two couplers in their first excited state, it computed the resulting change in the residual ZZ interaction of every pair of neighbouring qubits with an estimated error of at most 10~Hz, which resolves kHz-level shifts and identifies the pairs miscalibrated by these spectator excitations. Finally, in the driven $5\times5$ array, with a Hilbert space of dimension $\sim10^{36}$, it resolved a resonance with a gap of 45~kHz during the readout of the central qubit, in which the qubit excitation is transferred to two couplers, a process that a model of the measured transmon alone cannot capture. These examples are specific cases, chosen to illustrate the kind of information that SIMBA gives access to rather than to draw general conclusions about such devices.

However, equipped with this tool, we can now explore more fully the physics illustrated in this work. Sweeping device parameters, frequency allocations and fabrication disorder would turn the specific cases studied here into statements about classes of devices, and the same approach applies to other architectures, such as fluxonium arrays with transmon couplers.

\begin{acknowledgments}
The authors are grateful to Tianrui Xu and Adrien Moulinas for helpful discussions. This material is based upon work supported by the U.S. Department of Energy, Office of Science, National Quantum Information Science Research Centers, Quantum Systems Accelerator. Additional support is acknowledged from NSERC, the Ministère de l’Économie et de l'Innovation du Québec and the Fonds de recherche du Québec – Nature et technologie.

\emph{AI Disclosure.} We used Claude Opus 5.5 and Fable 5.2 for assistance with creating figures and code writing. We used Claude Opus 5.5 to review text content, grammar and style.
\end{acknowledgments}

\appendix
\crefalias{section}{appendix}

\begin{table*}[t]
\caption{\label{tab:frequencies}Bare qubit frequencies $\omega_q/2\pi$ (GHz) of the 77 transmons of the $11\times7$ array used in \cref{sec:delocalization}, arranged according to their position on the lattice. Nearest-neighbour qubits are detuned by at least $0.3$~GHz and next-nearest neighbours by at least $0.1$~GHz. The central $5\times5$ block used in \cref{sec:zz_results} and \cref{sec:floquet_results} is shown in bold.}
\begin{ruledtabular}
\begin{tabular}{cccccccccccc}
Row/column & 1 & 2 & 3 & 4 & 5 & 6 & 7 & 8 & 9 & 10 & 11 \\
\hline
1 & 6.95 & 6.63 & 6.04 & 6.68 & 6.08 & 6.38 & 6.81 & 6.39 & 6.91 & 6.35 & 6.83 \\
2 & 6.46 & 6.15 & 6.52 & \textbf{6.22} & \textbf{6.55} & \textbf{7.00} & \textbf{6.49} & \textbf{6.09} & 6.50 & 6.05 & 6.48 \\
3 & 6.02 & 6.76 & 6.01 & \textbf{6.79} & \textbf{6.06} & \textbf{6.65} & \textbf{6.19} & \textbf{6.64} & 6.20 & 6.67 & 6.18 \\
4 & 6.61 & 6.31 & 6.92 & \textbf{6.29} & \textbf{6.94} & \textbf{6.32} & \textbf{6.97} & \textbf{6.30} & 6.82 & 6.37 & 6.87 \\
5 & 6.03 & 6.78 & 6.43 & \textbf{6.73} & \textbf{6.14} & \textbf{6.69} & \textbf{6.10} & \textbf{6.71} & 6.12 & 6.72 & 6.11 \\
6 & 6.56 & 6.16 & 6.93 & \textbf{6.25} & \textbf{6.58} & \textbf{6.00} & \textbf{6.96} & \textbf{6.36} & 6.85 & 6.27 & 6.59 \\
7 & 6.26 & 6.80 & 6.45 & 6.77 & 6.13 & 6.75 & 6.21 & 6.66 & 6.07 & 6.70 & 6.17 \\
\end{tabular}
\end{ruledtabular}
\end{table*}

\section{Second-order Schrieffer--Wolff}
\label{app:2nd_order}

To understand the delocalization observed in \cref{fig:11x7_delocalization}, we first approximate each transmon qubit and coupler by a Duffing oscillator~\cite{transmon}
\begin{equation}
    \hH_j = \omega_j\hbd_j\hb_j + \frac{\alpha_j}{2}\hbd_j\hbd_j\hb_j\hb_j,
\end{equation}
where $\omega_j$ is the frequency of mode $j$, $\alpha_j$ its anharmonicity, and $\hb_j$ its annihilation operator. With $\hn_j = i n_{j,\mathrm{zpf}}(\hbd_j - \hb_j)$, the coupling between two modes $i$ and $j$ becomes
\begin{equation}
    J_{ij}\hn_i\hn_j = g_{ij}(\hbd_i - \hb_i)(\hb_j - \hbd_j),
\end{equation}
where $g_{ij} = J_{ij}n_{i,\mathrm{zpf}}n_{j,\mathrm{zpf}}$. Assuming that the detuning between the qubit band and the coupler band is large compared with their coupling, $g_{qc}/|\Delta_{qc}| \ll 1$, the qubits and the couplers can be decoupled from each other perturbatively. Following Ref.~\cite{Yan2018Coupler}, we apply to the Hamiltonian of \cref{eq:H_s,eq:7x7} the Schrieffer--Wolff transformation
\begin{equation}
    \begin{split}
    &\hat{U} =\\ 
    &\quad\exp\left\{\sum_{\langle q,c\rangle} \left[\frac{g_{qc}}{\Delta_{qc}}\left(\hbd_{q}\hb_{c} -\hb_{q}\hbd_{c}\right) -\frac{g_{qc}}{\Sigma_{qc}}\left(\hbd_{q}\hbd_{c} - \hb_{q}\hb_{c}\right) \right] \right\},
    \end{split}
\end{equation}
where the sum runs over all pairs formed by a qubit $q$ and one of its adjacent couplers $c$, with $\Delta_{qc} = \omega_{q} - \omega_c$ and $\Sigma_{qc} = \omega_{q} + \omega_c$. We treat the direct qubit-qubit couplings and the stray couplings between couplers as second-order quantities, on the same footing as $g_{qc}^2/\Delta_{qc}$. Keeping terms up to second order and dropping the counter-rotating terms of the resulting couplings, we obtain the effective Hamiltonian
\begin{equation}
\begin{aligned}
    \tilde{H} &= \hat{U}\hH\hat{U}^\dagger \\
    &\approx \sum_i \left(\tilde{\omega}_i\hbd_i\hb_i + \frac{\alpha_i}{2}\hbd_i\hbd_i\hb_i\hb_i\right) \\
    &\quad + \sum_{\langle q_iq_j\rangle}\tilde{g}_{q_iq_j}(\hbd_{q_i}\hb_{q_j}+\hb_{q_i}\hbd_{q_j}) \\
    &\quad + \sum_{\langle c_ic_j\rangle}\tilde{g}_{c_ic_j}(\hbd_{c_i}\hb_{c_j}+\hb_{c_i}\hbd_{c_j}),
\end{aligned}
\end{equation}
where now $\langle q_iq_j\rangle$ denotes two qubits connected by a common coupler $c$, and $\langle c_ic_j\rangle$ two couplers adjacent to a common qubit $q$. The renormalized parameters are
\begin{equation}
    \begin{aligned}
        \tilde{\omega}_{q} &\approx \omega_q + \sum_{c \in C(q)}g_{qc}^2\left(\frac{1}{\Delta_{qc}} - \frac{1}{\Sigma_{qc}}\right), \\
        \tilde{\omega}_c &\approx \omega_c - \sum_{q \in Q(c)}g_{qc}^2\left(\frac{1}{\Delta_{qc}} + \frac{1}{\Sigma_{qc}}\right), \\
        \tilde{g}_{q_iq_j} &\approx g_{q_iq_j}  + \frac{g_{q_ic}g_{q_jc}}{2}\left(\frac{1}{\Delta_{q_ic}} + \frac{1}{\Delta_{q_jc}} - \frac{1}{\Sigma_{q_ic}} - \frac{1}{\Sigma_{q_jc}}\right), \\
        \tilde{g}_{c_ic_j} &\approx g_{c_ic_j}  + \frac{g_{qc_i}g_{qc_j}}{2}\left(\frac{1}{\Delta_{c_iq}} + \frac{1}{\Delta_{c_jq}} - \frac{1}{\Sigma_{c_iq}} - \frac{1}{\Sigma_{c_jq}}\right),
    \end{aligned}
\end{equation}
where $C(q)$ is the set of couplers adjacent to qubit $q$, $Q(c)$ the set of the two qubits adjacent to coupler $c$, $\Delta_{cq} = -\Delta_{qc}$ and $\Sigma_{cq} = \Sigma_{qc}$. For simplicity, the stray couplings between next-nearest-neighbour qubits are not written explicitly, since they are unchanged to this order. Since the qubits and the couplers are now decoupled, each can be described by its own effective Hamiltonian. Taking all the couplers in their ground state gives the effective Hamiltonian of the qubits,
\begin{equation}
    \begin{split}
        \tilde{H}_Q 
        &= \sum_q\left(\tilde{\omega}_q\hbd_q\hb_q + \frac{\alpha_q}{2}\hbd_q\hbd_q\hb_q\hb_q\right) \\
        &\quad
        + \sum_{\langle q_iq_j\rangle}\tilde{g}_{q_iq_j}(\hbd_{q_i}\hb_{q_j}+\hb_{q_i}\hbd_{q_j}),
    \end{split}
\end{equation}
and taking all the qubits in their ground state gives that of the couplers,
\begin{equation}
    \begin{split}
        \tilde{H}_C 
        &= \sum_c\left(\tilde{\omega}_c\hbd_c\hb_c + \frac{\alpha_c}{2}\hbd_c\hbd_c\hb_c\hb_c\right) \\
        &\quad
        + \sum_{\langle c_ic_j\rangle}\tilde{g}_{c_ic_j}(\hbd_{c_i}\hb_{c_j}+\hb_{c_i}\hbd_{c_j}).
    \end{split}
\end{equation}
The delocalization is then obtained by diagonalizing $\tilde{H}_Q$ and $\tilde{H}_C$ separately, each in its single-excitation manifold. This diagonalization is performed numerically, but involves only small matrices, whose dimension is the number of modes of each kind, that is, 77 for the qubits and 136 for the couplers in the example of \cref{sec:delocalization}.

\newpage
\bibliography{references.bib}

\end{document}